\documentclass[pdflatex,sn-vancouver-num]{sn-jnl} 

\usepackage{graphicx}
\graphicspath{{figures/}}
\usepackage{multirow}
\usepackage{amsmath,amssymb,amsfonts}
\usepackage{amsthm}
\usepackage{mathrsfs}
\usepackage[title]{appendix}
\usepackage{xcolor}
\usepackage{textcomp}
\usepackage{manyfoot}
\DeclareNewFootnote{A}[gobble]
\usepackage{booktabs}
\usepackage{array}
\usepackage{tabularx}
\usepackage{makecell}
\usepackage{float}
\usepackage{subfig}
\usepackage{enumitem}
\usepackage{url}
\newcommand{\manuscripttablefont}{\fontsize{9}{11}\selectfont}
\hypersetup{bookmarksdepth=2}

\newcommand{\manuscriptdisplayspacing}{%
  \setlength{\abovedisplayskip}{8pt plus 2pt minus 2pt}%
  \setlength{\belowdisplayskip}{8pt plus 2pt minus 2pt}%
  \setlength{\abovedisplayshortskip}{8pt plus 2pt minus 2pt}%
  \setlength{\belowdisplayshortskip}{8pt plus 2pt minus 2pt}}
\AddToHook{cmd/normalsize/after}{\manuscriptdisplayspacing}
\AtBeginDocument{\manuscriptdisplayspacing\allowdisplaybreaks[0]}
\newlength{\widepagewidth}
\begin{document}

\title[An event-based causal analysis pipeline for calcium transients]{An Event-Based Causal Analysis Pipeline for Calcium Transients}

\author*[1]{\fnm{Sadiq A.} \sur{Adedayo}}\email{sadiq.adedayo@univie.ac.at}
\affil*[1]{\orgdiv{UniVie Doctoral School of Computer Science}, \orgname{University of Vienna}, \orgaddress{\city{Vienna}, \country{Austria}}}
\artnote{Sadiq A. Adedayo: ORCID \url{https://orcid.org/0000-0003-2990-142X}.}

\abstract{\textbf{Background}: Calcium fluorescence combines activity onset with
indicator kinetics and calcium clearance. We tested the causal initiation
hypothesis (CIH): when acquisition preserves event order, rising increments
should recover directed edges more accurately than falling increments.
\textbf{Methods}: We compared fluorescence representations using fastC-GC,
fastC-GC*, and PCMCI+ as causal structure learning methods and conditional
VAR-Granger as a predictive baseline. Synthetic experiments assessed known
edges; zebrafish recordings assessed representation sensitivity.
\textbf{Results}: Across ten independent static networks, mean edge-recovery
F1 for rise versus fall was 0.833 versus 0.502 for fastC-GC and 0.462 versus 0.232
for fastC-GC*. The corresponding false-positive rate (FPR) increases were 0.010
and 0.028. This rise--fall advantage did not give a consistent ranking across
dynamic scenarios or against full-trace and AR(1)-innovation inputs.
Selecting rising frames also reduced the contiguous samples available for
lagged inference. Shared observation noise impaired recovery across methods.
Graphs from three zebrafish recordings from two fish changed with
representation, method, and smoothing; their accuracy could not be measured
without edge-level truth.
\textbf{Conclusions}: Rise increments improved static rise--fall recovery at
an FPR cost, but the advantage depended on the simulation and analysis design.
Physical timing, retained sample support, and comparisons with full trace and
kinetics-aware inputs are necessary to interpret a rise-based graph.
Biological edges remain putative effective connections.}


\maketitle

\section{Background}
\label{sec:intro}

Calcium imaging makes it possible to observe large neuronal populations at
cellular resolution in larval zebrafish \citep{chen2013gcamp6,ahrens2013whole}.
The recorded fluorescence, however, is neither a spike train nor a direct
measurement of a synapse. It is a noisy, temporally filtered observation of
intracellular calcium. Indicator kinetics and acquisition rate shape the
recorded waveform before any causal analysis begins. Partial observation,
mixing between regions of interest (ROIs), denoising, and source separation can
then change the apparent timing and dependence among traces
\citep{pnevmatikakis2016cnmf,friedrich2017oasis,zhang2024gcamp,
barnett2017detectability,chen2023granger,mukamel2009automated,
pnevmatikakis2019pipelines,stringer2019processing,adedayo2026bss}. Both the
learning algorithm and the fluorescence representation therefore shape the
resulting network estimate.

Causal structure learning (CSL) seeks directed relations in observational data
under an explicit set of assumptions. Within this family, Granger causality
(GC) asks whether the modeled history of one process improves prediction of
another \citep{granger1969,seth2015granger}. Earlier analyses of zebrafish
spinal activity recovered broad ipsilateral organization
\citep{devicofallani2015hierarchy}. A later analysis did not recover consistent
rostrocaudal direction at 4~Hz, which the authors attributed in part to limited temporal resolution
\citep{chen2023granger}. Anatomical studies provide useful expectations about
ipsilateral, contralateral, and rostrocaudal organization, but they do not give
edge-level truth for the imaged ROIs
\citep{warp2012patterned,masino2005fictive,fidelin2014inhibition}. For this
reason, we describe biological edges as \emph{putative effective connectivity},
not as identified synapses.

The shape of a calcium transient suggests one way to make the timing problem
more explicit. Action potentials and sufficiently strong depolarization can
produce a rise in intracellular calcium that appears as a filtered increase in
fluorescence \citep{hires2008geci,ali2020interpreting,zhang2024gcamp}. When
several neurons are active during the same bout, their rising phases may provide
markers of relative onset. The relevant question is not whether two ROIs rise
together. It is whether a rise in ROI $i$ precedes and improves prediction of a
later rise in ROI $j$ after the modeled history has been taken into account.
Temporal precedence alone is not causal evidence: common input, omitted
neurons, and measurement dynamics can produce the same pattern
\citep{seth2015granger,barnett2017detectability}.

The falling phase has a different ambiguity. Fluorescence declines as calcium
is extruded, sequestered, buffered, redistributed, and filtered by the indicator
\citep{mata2005pumps,pottorf2002pump,cornelisse2007calcium,
ali2020interpreting}. The decline depends on the previous calcium load and can
vary across cells; reduced ongoing firing can also lower fluorescence
\citep{forli2018bidirectional}. A fall may consequently contain useful
information, but its timing is harder to assign to a newly initiated event.

This physiological asymmetry motivates the \emph{causal initiation hypothesis}
(CIH). When the acquisition rate resolves event order, positive increments
should preferentially localize newly initiated calcium events. The expected
postpeak decline should mainly reflect earlier activity and fitted kinetics.
The fastC-GC/fastC-GC* marginal and conditional criteria can then test candidate
directions among the observed ROIs. CIH does not assert that every rise is a
spike or a cause, nor does it assert that falls are uninformative. It predicts a
comparative advantage that can fail when the acquisition or representation
does not preserve onset order.

\begin{figure}[!t]
    \centering
    \includegraphics[width=\linewidth]{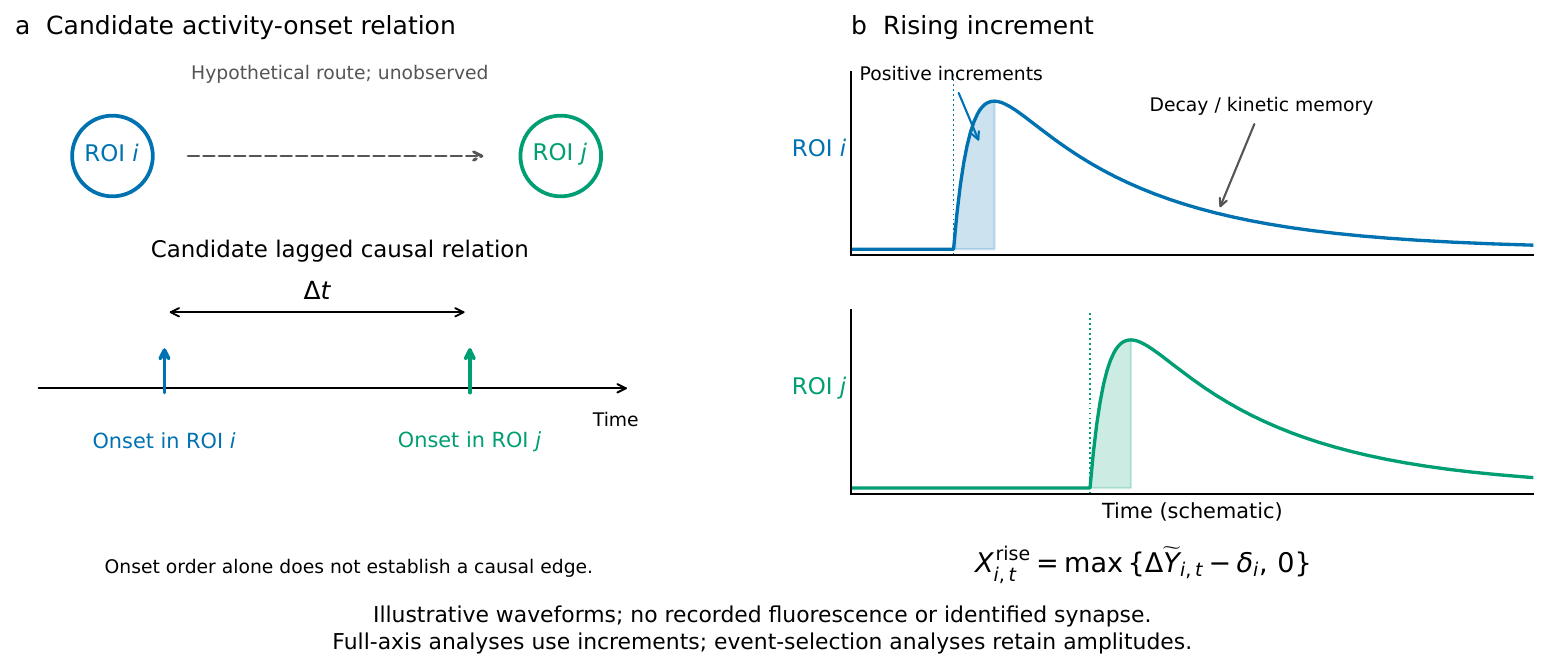}
    \caption{Physiological rationale and operational definition of the rise
    hypothesis. \textbf{a}, Possible relation between activity onsets.
    \textbf{b}, Definition of a rising increment. The static benchmark uses the
    increment directly, as do the matched full-axis analyses. The episodic and
    legacy empirical analyses use increments to select fluorescence amplitudes.
    This vector schematic uses illustrative onset curves and the author's
    conceptual relation; it contains no empirical image data.}
    \label{fig:conceptual-rise-pipeline}
\end{figure}

We therefore test CIH only where somatic rises can be separated from slower
tails and enough contiguous lagged pairs remain. Full trace, autoregressive
innovation, fall, fall residual, and deconvolved inputs provide comparisons
with different amounts of kinetic memory. Plateaus, oscillations, overlapping
transients, saturation, state dependence, common input, and omitted neurons are
treated as possible failure modes rather than folded into the hypothesis.
Figure~\ref{fig:conceptual-rise-pipeline} distinguishes two uses of the rise:
the static benchmark analyzes increments on the complete time axis, whereas
the episodic and selected-frame analyses use increments to choose fluorescence
samples.

We use fastC-GC and fastC-GC* as the CSL algorithms evaluated here
\citep{adedayo2026fastcgc}. They were inspired by the c-GC/c-GC* framework for
combining marginal and conditional Granger evidence
\citep{adedayo2025reexamining}. PCMCI+ supplies a constraint-based timeseries
CSL comparator \citep{runge2020pcmciplus}, and conditional VAR-Granger supplies
a regression-based predictive baseline \citep{granger1969,barnett2014mvgc}.
These methods answer related but nonidentical questions. Matched inputs allow us
to test whether a rise--fall result depends on the learning rule; they do not
make the four outputs semantically interchangeable.

Several established preprocessing methods address the same measurement problem
from another direction. CNMF, OASIS, and kinetic inversion estimate latent
activity from fluorescence
\citep{pnevmatikakis2016cnmf,friedrich2017oasis,yaksi2006reconstruction,
vogelstein2009spike}, and benchmark studies support their use as
kinetics-aware comparators \citep{theis2016benchmarking,berens2018benchmarking}.
Network inference also depends on state and interburst activity
\citep{stetter2012connectivity,orlandi2014transfer}, while reconstruction
quality changes with indicator dynamics, signal quality, and sampling
\citep{mishchenko2011bayesian,lutcke2013topology}. Previous work has
differentiated fluorescence before GC or thresholded rising phases before
delayed local transfer entropy \citep{stetter2012connectivity,
ghirga2021connections}; deconvolution has likewise preceded the analysis of
rhythmic spinal activity \citep{kwan2010spinal}.

This study evaluates when a rise--fall representation contrast improves
directed-edge recovery. Its contribution is a controlled comparison of
representations derived from the same traces, an explicit distinction between
rise increments and rise-selected fluorescence, and tests of the conditions
under which the comparison fails. The fastC-GC/fastC-GC* estimators are held fixed across representations;
matched PCMCI+ and VAR-Granger analyses test dependence on the estimator.
A targeted LPCMCI analysis preserves its partial ancestral graph before a
lagged-skeleton comparison \citep{gerhardus2020highrecall}. We also evaluate
event detection separately from graph recovery. OASIS provides fixed
preprocessing; joint fluorescence--connectivity models, JRNGC, CAUSE, and
TS-ICD are outside this evaluation
\citep{mishchenko2011bayesian,zhou2024jrngc,zhang2020cause,rohekar2023tsicd}.

\section{Methods}
\label{sec:methodology}

\subsection{Scientific target and applicability}
\label{subsec:scientific-target}

Let $Y_{i,t}$ be normalized fluorescence for ROI $i$ at frame $t$. An edge
$i\rightarrow j$ returned by fastC-GC or fastC-GC* is a lagged causal relation in the
learned structure over the observed ROIs. The algorithms retain the relation
through joint marginal and conditional dependence criteria
\citep{adedayo2025reexamining}; correlation, residual regression, and
permutation statistics implement that decision. The scientific target is thus
a directed relation in the modeled observational system. An inferred edge is
not automatically an anatomical synapse or an intervention effect.

The timing interpretation requires five measurement conditions. First, rises must be distinguishable
from slower tails. Second, the frame rate must resolve the delays of interest.
Third, event selection must leave enough reliable rise samples and contiguous
lag pairs. Fourth, motion, ROI mixing, drift, saturation, and preprocessing
effects must be controlled well enough that they do not define the apparent
order. Finally, each analysis window must be approximately stationary or
explicitly segmented. These are interpretation criteria, not conditions
verified for every archived recording.

Synthetic checks and a processed-trace audit of all nine available recordings
assess the conditions that can be evaluated from the archived data. The raw
movies and direct measures of motion, neuropil contamination, and saturation
are unavailable, so the empirical graphs remain descriptive. Full trace,
first-order autoregressive (AR(1)) innovation, fall, residual fall, and
surrogate controls challenge the rise interpretation from different angles.
Under the proposed prospective protocol, a failed measurement criterion would
return no inference for the affected analysis (Supplementary
Section~\ref{sec:supp-proposed-protocol}); the archived fits did not apply
every proposed gate.

\begin{table}[tbp]
\centering
\caption{Experiment map. Full-axis analyses transform values at every frame;
selected-frame analyses fit fluorescence amplitudes retained by phase masks.
Network realizations and simulation replicates are the uncertainty units shown;
empirical summaries are descriptive.}
\label{tab:experiment-map}
\manuscripttablefont
\setlength{\tabcolsep}{3pt}
\begin{tabularx}{\linewidth}{@{}>{\raggedright\arraybackslash}p{0.18\linewidth}>{\raggedright\arraybackslash}X>{\raggedright\arraybackslash}p{0.23\linewidth}>{\raggedright\arraybackslash}p{0.20\linewidth}@{}}
\toprule
Experiment & Input and time axis & Reference target & Summary unit \\
\midrule
Static networks & Full-axis fluorescence, innovations, rise/fall increments, fall residual & Known directed edges & 10 network realizations \\
Matched dynamic & Same full-axis matrices for four methods; physical lag one & Episode-specific graphs and their union & 20 paired replicates \\
Confounding and signed-input checks & Shared full-axis matrices; physical lags & Directed or skeleton truth; empty cross-phase truth & 20 paired replicates \\
Episodic selection & Phase-selected fluorescence in compressed or segment-aware physical time & Union of episode edges; empty fall controls & 20 paired replicates \\
Calibration and temporal screen & Held-out threshold/onset tasks; onset-order screening & Event times or graph truth, depending on task & 8 or 20 replicates \\
Matched motorneuron & Full-axis rise/fall or OASIS outputs & No empirical edge truth & 3 recordings, 2 fish \\
Legacy motorneuron & Pair-selected fluorescence at physical lag one & No empirical edge truth & 3 recordings, 2 fish \\
\bottomrule
\end{tabularx}
\end{table}

\subsection{Observation model and hypotheses}
\label{subsec:observation-model}

The working model separates latent calcium-related activity from its
fluorescence observation. For ROI $i$,
\begin{align}
    Y_{i,t} &= b_i + a_i C_{i,t} + \varepsilon_{i,t}, \label{eq:obs}\\
    C_{i,t} &= \gamma_i C_{i,t-1} + S_{i,t}, \qquad
    0 \leq \gamma_i < 1,\quad S_{i,t} \geq 0, \label{eq:calcium}
\end{align}
where $C_{i,t}$ is latent calcium-related activity, $S_{i,t}$ is a nonnegative
event increment, $\gamma_i$ describes decay persistence, and
$\varepsilon_{i,t}$ contains noise and unmodeled contamination. Equations
\ref{eq:obs} and \ref{eq:calcium} are a working observation model rather than a
complete account of calcium physiology. They follow the AR(1) structure used
in sparse nonnegative deconvolution
\citep{vogelstein2009spike,pnevmatikakis2016cnmf,friedrich2017oasis}; the
static benchmark instead uses a finite-rise double-exponential waveform. A
positive fluorescence increment is treated as a candidate marker for
$S_{i,t}$. Full-trace, AR(1)-innovation, and OASIS comparisons test how much of
the result depends on that simplified treatment of kinetic memory.

The primary comparison is edge recovery from rise versus fall increments.
We report F1 and false-positive rate (FPR) together; no numerical bound on an
acceptable FPR increase was defined, so an F1 increase alone does not establish
a joint recovery--error criterion. Secondary analyses
compare rise with the full trace, AR(1) innovation, and OASIS while varying
kinetics, noise, sampling, common input, thresholds, smoothing, and recording.
Two diagnostic analyses address the possibility that rectification or
phase selection creates the result. One compares signed AR(1) innovations with
their nonnegative projection in excitatory, mixed-sign, and rebound
simulations. The other tests whether a source fall residual predicts a later
target rise on the complete physical timeseries. Dynamic A has no true
cross-phase edges; every retained relation in that channel is therefore a
false positive for the stated estimand.

\subsection{Data preparation and signal representations}
\label{subsec:representations}

We used the archived ROI exclusions, artefact corrections, and smoothed and
unsmoothed fluorescence matrices. Extraction and preprocessing can alter
network inference \citep{pnevmatikakis2019pipelines,stringer2019processing,
giovannucci2019caiman,adedayo2026bss,chen2023granger}. The processed-trace
audit measures drift, split-half mean and variance change, lag-one
autocorrelation, event density, rise count, and signal-to-noise ratio, but raw
motion, neuropil, and saturation information cannot be recovered from the
archived matrices
\citep{chen2023granger,yaksi2006reconstruction,vogelstein2009spike}.

Let $\widetilde{Y}_{i,t}$ denote the trace supplied to representation construction.
The rise--fall empirical inputs were the archived case-C and case-D $\Delta F/F$ matrices;
no additional baseline normalization or smoothing was applied. Case C used
artefact-corrected traces and case D additionally used smoothing. Exact
upstream baseline and smoothing parameters were unavailable. The separate
OASIS analysis used both unsmoothed and smoothed fluorescence. Synthetic observations
were generated as described below.
The study uses two analysis paths. Static and matched full-axis analyses retain
the complete time axis and transform the value at each frame. Episodic and
legacy empirical analyses instead use rise, fall, or residual-fall masks to
select fluorescence amplitudes. The selected samples are then analyzed either
in pairwise event pseudotime or at their original frame positions with lag
pairs blocked across discontinuities. These paths answer different questions
and are never pooled.

\paragraph*{Full trace and AR(1) innovation.}
\begin{equation}
    X^{\mathrm{full}}_{i,t}=\widetilde{Y}_{i,t},
    \label{eq:full-trace}
\end{equation}
and
\begin{equation}
\begin{aligned}
    X^{\mathrm{innovation}}_{i,1} &= \max\{\widetilde{Y}_{i,1},0\},\\
    X^{\mathrm{innovation}}_{i,t} &=
    \max\{\widetilde{Y}_{i,t}-\widehat{\gamma}_i\widetilde{Y}_{i,t-1},0\},
    \quad t=2,\ldots,T,
\end{aligned}
\label{eq:ar-innovation}
\end{equation}
The static benchmark supplied the simulator persistence
$\widehat\gamma_i=\exp(-d/\tau_d)$, where $d$ is the downsampling factor and
$\tau_d$ the native decay constant. The matched dynamic, confounding, and
empirical representations instead fitted declining samples. With
$\mathcal D_i=\{t:\widetilde Y_{i,t-1}>0,\ 0\leq\widetilde Y_{i,t}
\leq\widetilde Y_{i,t-1}\}$, the estimate was
\begin{equation}
\widehat\gamma_i=\operatorname{clip}_{[0,0.999]}
\left(\frac{\sum_{t\in\mathcal D_i}\widetilde Y_{i,t-1}\widetilde Y_{i,t}}
{\sum_{t\in\mathcal D_i}\widetilde Y_{i,t-1}^2}\right),
\label{eq:decline-fit}
\end{equation}
using 0.95 when the set was empty or the denominator zero. Thus the static
innovation comparator had simulator-supplied kinetic information. Both forms
remove a predicted decline before rectification; neither is an OASIS event
estimate. Threshold calibration used a separate prefix fit described below.

\paragraph*{Rising and falling segments.}
For a fixed noise tolerance $\delta_i\geq0$,
\begin{align}
    X^{\mathrm{rise}}_{i,1} &=0,&
    X^{\mathrm{rise}}_{i,t} &=
      \max\{\widetilde{Y}_{i,t}-\widetilde{Y}_{i,t-1}-\delta_i,0\},
      \quad t=2,\ldots,T, \label{eq:rise}\\
    X^{\mathrm{fall}}_{i,1} &=0,&
    X^{\mathrm{fall}}_{i,t} &=
      \max\{\widetilde{Y}_{i,t-1}-\widetilde{Y}_{i,t}-\delta_i,0\},
      \quad t=2,\ldots,T. \label{eq:fall}
\end{align}
Equations~\ref{eq:rise} and \ref{eq:fall} describe the magnitude of a positive
or negative change beyond the fixed tolerance. Rectification creates positive
masks and discards the sign of the original difference, so the resulting graph
cannot label an edge as excitatory or inhibitory. A signed-input diagnostic
retains negative samples, but its absolute dependence score still cannot
identify sign. Full-axis analysis retains every frame. Compressed mode joins
selected samples in pairwise pseudotime, whereas physical mode keeps their
original positions and can use segment identifiers to prevent invalid lag
pairs. Neither $\delta_i$ nor denoising is selected by inspecting a graph.

The empirical and episodic analyses retained the inherited, permissive choice
$\delta_i=0$, whereas the static grid used 0.05. To show how this choice changes
sample support, an eight-replicate, four-node sensitivity experiment calibrated
fixed thresholds $\{0,0.02,0.05\}$ and ROI-specific median absolute deviation
(MAD) rules on the first 40\% of frames, then evaluated the remaining 60\%.
This experiment measures a support--recovery trade-off. It does not estimate a
noise floor for the biological data or define a universal threshold.

The threshold calibration used 800 frames, with the first 320 for calibration
and the last 480 for graph evaluation. AR-residual MAD rules used a fitted AR(1) intercept
and slope on the prefix, clipping the slope to $[-0.995,0.995]$ and using zero
slope for a zero-variance predictor. The residual scale was bounded below by
$10^{-6}$. This fit differs from Equation~\ref{eq:decline-fit}.

The onset benchmark generated six single-event traces and two null traces per
replicate, with heterogeneous rise and decay constants. Over eight replicates, a held-out
prefix calibrated either first differences or AR(1) residuals. Threshold
crossing, sustained innovation, and a finite-rise/exponential-decay template
were then evaluated against known onset times.

\subsection{Synthetic model and directed estimators}
\label{subsec:synthetic-ar-generator}

The static simulator propagated binary events on a directed graph, then
filtered those events into fluorescence. Let $A_{ij}=1$ denote a true edge
$i\rightarrow j$ and $U_{j,t}\in\{0,1\}$ a latent event at target $j$.
The update was
\begin{equation}
 U_{j,t}=E_{j,t}\ \lor\
 \left[H_{j,t}\land\bigvee_{i:A_{ij}=1}U_{i,t-1}\right],
 \label{eq:synthetic-events}
\end{equation}
where spontaneous events $E_{j,t}$ have Bernoulli probability 0.012 and
target-level transmission $H_{j,t}$ has probability 0.85. Transmission is
accepted once per target with an active parent, not independently for each
incoming edge. This finite binary simulator is not a linear VAR model and
does not require a VAR spectral-stability constraint.

For each of ten network realizations, $N$ was obtained by truncating a
uniform draw on $[6,13)$. Each graph contained $N-2$ distinct directed edges,
with ipsilateral draw probability 0.65. Realized networks contained 7--12 ROIs
and 5--10 edges. Synthetic sides partitioned the first $\lfloor N/2\rfloor$
ROIs from the remainder. Twenty activity realizations per network were
randomly split into ten calibration and ten evaluation realizations, with
the same split across observation conditions.

Each event was convolved with the peak-normalized response formed from
\begin{equation}
 h(u)=\frac{1-\exp(-u/\tau_r)}{\exp(u/\tau_d)},\qquad u\geq0,
 \label{eq:transient-kernel}
\end{equation}
on support $0,\ldots,\lceil6\tau_d\rceil$. Amplitudes were
$\max\{1+0.3Z,0.2\}$ for standard-normal $Z$. Independent and common
Gaussian observation noise were added before a centered width-five moving
average with zero-padded ends. Native rise and decay constants were 5 and
14 frames. The noisy condition increased independent noise SD from 0.03 to
0.08; slow decay used 28 frames; low frame rate retained every second frame;
shared input added common noise SD 0.10. Here the label ``shared input''
denotes observation noise, not a hidden dynamic parent. Every condition used
3000 native frames and rise/fall tolerance 0.05.

The episodic family instead generated a declared sequence of graphs and
selected samples by transient phase. Its selected-frame and matched full-axis
analyses differ in input support and estimand. As subsampling can distort GC
detectability \citep{barnett2017detectability}, delays below one acquisition
interval cannot be interpreted as resolved frame-to-frame order. Additional
dynamic settings are recorded in Supplementary
Section~\ref{sec:supp-reproduction-settings}.

\subsubsection{fastC-GC/fastC-GC* analysis}

We used fastC-GC and fastC-GC* \citep{adedayo2026fastcgc}, inspired by the
c-GC/c-GC* framework \citep{adedayo2025reexamining}. Conditioning-depth
analysis distinguishes the tested lag from additional modeled history
\citep{adedayo2026conditioning}. Both algorithms
first measure absolute association between a lagged source and the current
target, then ask how much association remains after the declared conditioning
history is removed. The lag assigns direction in time, but the absolute score
does not distinguish excitation from inhibition. Circular shifts of the source
provide a reference distribution. The graph rule excludes self-links and, when
several lags are tested, retains the nonself relation with the largest
conditional score. Supplementary Section~\ref{sec:supp-implementation} gives
the calcium-specific sample construction, event modes, and recorded
inference settings.

The legacy selected-frame analysis used archived recordings F3T1, F3T2, and
F5T2. Each contains 1000 frames at 4~Hz, with 14, 11, and 17 retained ROIs,
respectively. The archive does not document why these three recordings were
selected, so the eligibility audit covers all nine available recordings. Cases
C and D isolate the smoothing step: both remove labelled bad ROIs
and correct annotated artefacts, but only D adds smoothing. Cases A and B
retain bad ROIs or uncorrected artefacts and are not used for the matched main
comparison. The fastC-GC/fastC-GC* fits used physical event time, lag one, 1000 shifts,
$\alpha=0.05$, and separate Benjamini--Hochberg (BH) families for each
recording, case, algorithm, and representation. The paired multiplicity
comparator omitted BH, and the sustained-run filter was disabled.

For the empirical OASIS sensitivity analysis, automatic AR(1) kinetics produced
an event estimate and a denoised fluorescence estimate from both unsmoothed
and smoothed fluorescence. The same OASIS matrices were supplied to all four
methods at maximum lag three and $\alpha=0.05$. fastC-GC/fastC-GC* used 1000 shifts;
PCMCI+ and VAR-Granger used their native tests; and every method applied BH
within its declared testing family. Anatomical summaries used binary retained
lagged links so that method-specific score scales were not mixed. OASIS was
fixed preprocessing, not ground-truth event timing, and all resulting graphs
were descriptive.

\subsubsection{PCMCI+ and conditional VAR-Granger baselines}

PCMCI+ used Tigramite's linear partial-correlation test with
a conditional-independence screening threshold of 0.05 and BH adjustment
\citep{runge2020pcmciplus}. Tigramite also stores contemporaneous marks, but the
recovery and anatomical summaries retain only BH-filtered lagged directed
links. Conditional VAR-Granger fitted all ROI histories in a single linear
model, tested each candidate source with a nested-model omnibus F test, applied
BH across ordered source--target pairs, and recorded companion-matrix stability
\citep{barnett2014mvgc}. This baseline measures predictive improvement; it is
not relabelled as a CSL output.

The matched dynamic comparison supplied all four methods with identical full,
AR(1) innovation, rise, fall, and fall-residual matrices. Twenty paired replicates
covered three declared episode-topology scenarios: noncausal falls, overlapping causal
fall propagation, and the same propagation with misspecified kinetics. Each
series had 1500 frames; all fits used physical time, lag one, and
$\alpha=0.05$. fastC-GC/fastC-GC* depth one was primary and depths two and three were
sensitivity analyses.

The confounding extension crossed the five representations and 20 paired replicates
with three observation regimes. The native regime preserved the original
observations. The shared-noise regime added a common measurement component,
whereas the hidden-driver regime added an unobserved sixth node that drove two
observed nodes with a lag. This distinction matters: shared observation noise
and a latent dynamic cause violate the model in different ways. LPCMCI was used
only in this targeted analysis. The common comparison used a deliberately
lossy lagged-skeleton projection. LPCMCI orientations were therefore not ranked
against the directed outputs of the other methods.

A separate matched motorneuron comparison supplied all four methods with the
same full-axis case-C or case-D rise/fall matrix at lag one and $\alpha=0.05$.
fastC-GC/fastC-GC* used 6000 shifts, add-one probabilities, and BH; the other methods
used their native tests. Binary retained edges made anatomical summaries
comparable. Unlike this common-input design, legacy fastC-GC uses pair-specific
selection that cannot be passed unchanged to one multivariate PCMCI+ or VAR fit.

\subsection{Validation and falsification}
\label{subsec:validation}

\subsubsection{Synthetic ground truth}

The static grid used ten independent, ipsilaterally biased networks with 7--12
ROIs and 5--10 edges. Native, noisy, slow-decay, low-frame-rate, and shared-input
conditions each had 20 replicates split equally between calibration and evaluation;
traces had 3000 frames before low-rate subsampling. fastC-GC/fastC-GC* received
identical full, AR(1) innovation, OASIS, rise, fall, and residual-fall inputs.
All six representations used the same settings: 1000 shifts,
conditioning depth two, tested lag one, marginal $\alpha=0.01$ and
conditional $\beta=0.001$, without BH. Edge-level calibration was not established for these static analyses. The
simulations follow known-topology fluorescence benchmarks
\citep{stetter2012connectivity,orlandi2014transfer,lutcke2013topology}.

The episodic evaluation used 20 replicates of 1500 frames, three 20--28-frame rise
episodes, one-frame propagation, and a fixed sequence of episode-specific graphs. Truth was the
union of episode adjacencies; independent falls had no inter-ROI propagation,
and physical mode rejected pairs crossing episode or phase boundaries. Falls were negative controls,
not a model of biological initiation.

Pairwise pseudotime was compared with segment-aware physical lags. An
eight-replicate extension used within-bout lag/depth pairs 1/1, 2/2, and 3/4, 1000
shifts, and nominal BH filtering for continuity with earlier fall-propagation
checks.

\subsubsection{Statistical analysis}

Static edge-recovery results use held-out evaluation realizations
\citep{theis2016benchmarking,berens2018benchmarking}, with network realization
as the uncertainty unit ($n=10$), averaging activity realizations and
conditions within a network. We use 20,000 percentile bootstrap resamples
and exhaustive two-sided sign
flips over the $2^{10}$ paired network differences. Holm correction is separate
within algorithm and metric across four primary rise--comparator contrasts
(full trace, innovation, fall, fall residual). A five-comparator sensitivity
family includes OASIS. Unadjusted intervals and adjusted tests need not give
identical decisions. These analyses were not preregistered; ``primary'' and ``declared'' identify
analysis roles.

Matched dynamic comparisons use paired simulation replicates ($n=20$), 2000
percentile bootstrap resamples of paired differences, and two-sided
random sign-flip tests of the absolute mean difference with 9999 sign
vectors and add-one probabilities. Holm correction covers each complete
table: 180 between-method tests, 120 depth tests, and 100 confounding
contrasts, including both F1 and FPR. The 90 and 60 F1 comparisons reported
in Results are subsets of those families.

Signed-versus-rectified comparisons use 5000 bootstrap resamples and 19,999
sign vectors, with Holm correction across 108 finite metric contrasts.
Undefined metrics are omitted pairwise. Archived scoring sets
precision to zero for empty recovered graphs and F1 to zero when precision
plus recall is zero. Empty-truth fall controls are presented as FPR, not F1.
Anatomical ratios are undefined when their opportunity sets are empty or
their denominator is zero; summaries omit these values and report the
nonempty graph count. No biological population test is performed on the
three recordings from two fish.

Threshold and onset intervals resample eight replicates using 20,000 percentile
bootstrap draws. Episodic recovery intervals use 20,000 bootstrap resamples
of simulation realizations. These uncertainty summaries do not establish
edge-probability calibration.

\subsubsection{Cross-fitted screen for temporal order}
\label{subsec:temporal-prior-screen}

Within episodes, matched rise onsets outside a deadband voted forward or
reverse. Direction required at least two decisive votes and consistency
$\geq0.75$; other pairs were ambiguous or unmatched. A hard rule admitted one,
both, or neither orientation, while a beta-smoothed rule weighted multiplicity
without removing hypotheses. Four episodes trained the state, four evaluated
it, and the folds were swapped.

An eight-replicate ablation compared hard and soft priors with unrestricted
physical-time fastC-GC. A separate causal-algorithm-free, 20-replicate five-node map
crossed delays $\{1,2,4,8\}$, downsampling $\{1,2,4\}$, and observation regimes.
Passage required coverage and unconditional direction accuracy $\geq0.90$, candidate density
$\leq0.60$, success in at least 80\% of replicates, and an adjacent passing cell.

The case-D screen used all nine recordings in 240-frame alternating-fold
windows, lags one to three, deadbands zero or one, zero rise tolerance, a
two-sample minimum run, and 20 within-segment shifts per ROI. Passage required
candidate density $\leq0.60$, held-out replication $\geq0.80$, and positive
excess over the fold-null 95th percentile. Without edge truth or a causal
algorithm, coverage, direction accuracy, and F1 were undefined.

\subsubsection{Nulls and fall-residual test}

For each edge, the estimator circularly shifted the source vector, or its
residualized counterpart, relative to the target. This preserves source values
and cyclic autocorrelation except at the wrap boundary, but disrupts
source--target alignment and does not preserve cross-ROI covariance, shared
time-varying input, or nonstationary bouts. The null therefore assumes
approximate stationarity and does not deconfound. Reversed-time controls
preserved trace values, duration, and event membership while probing dependence
on time direction; shape-matched donor recordings preserved donor dynamics
while breaking association with the original recording and case. These controls
are diagnostic, not exchangeable null replicates or population evidence.

For the residual-fall criterion, fitted persistence defines the expected
decline without an event and the fall residual:
\begin{align}
    \widehat{D}_{i,1}&=0, \nonumber\\
    \widehat{D}_{i,t}
      &=\max\{(1-\widehat{\gamma}_i)\widetilde{Y}_{i,t-1},0\},
      \quad t=2,\ldots,T, \label{eq:expected-decline}\\
    R^{\mathrm{fall}}_{i,t}
      &=\max\{X^{\mathrm{fall}}_{i,t}-\widehat{D}_{i,t},0\},
      \quad t=1,\ldots,T. \label{eq:fall-residual}
\end{align}
The criterion asks whether an algorithm retains a relation from source fall-
residual history to later target rises under its native conditioning system.
The falsification used the complete physical timeseries at lag one. Mixed-fall
experiments used the same representation at source and target and estimate a
different relation. Reproducible excess over the empty cross-phase truth
restricts CIH because reduced firing, inhibition, state change, or kinetic
misspecification remain possible
\citep{forli2018bidirectional,ali2020interpreting,fidelin2014inhibition}.

Additional diagnostics compared signed with rectified inputs across 20 paired replicates,
swept fastC-GC/fastC-GC* depths $\{1,2,3\}$, and used F3T1 unsmoothed fluorescence for a
5000-shift threshold sweep and three permutation runs at 500--5000 shifts.
Absolute scores did not assign edge signs; all were sensitivity analyses, not
population inference.

\subsubsection{Biological benchmark and graph summaries}

Processed motorneuron recordings from \citet{devicofallani2015hierarchy}, as
processed and reanalyzed by \citet{chen2023granger}, and an illustrative
hindbrain trace from \citet{severi2018hindbrain} formed the biological
benchmark. Ipsilateral and rostrocaudal motifs are checks, not edge truth
\citep{warp2012patterned,masino2005fictive,fidelin2014inhibition}.

For representation $q$, case $c$, and recording $r$, let $a_{ij}^{(q,c,r)}\geq0$
be the retained score for $i\rightarrow j$, and let $\mathcal{P}_{\mathrm I}$
and $\mathcal{P}_{\mathrm C}$ contain eligible same-side and opposite-side
pairs. Opportunity-normalized means are
\begin{align}
    \overline{a}_{\mathrm I}^{(q,c,r)}
      &=|\mathcal{P}_{\mathrm I}|^{-1}
        \sum_{(i,j)\in\mathcal{P}_{\mathrm I}}a_{ij}^{(q,c,r)},
        \label{eq:mean-ipsilateral}\\
    \overline{a}_{\mathrm C}^{(q,c,r)}
      &=|\mathcal{P}_{\mathrm C}|^{-1}
        \sum_{(i,j)\in\mathcal{P}_{\mathrm C}}a_{ij}^{(q,c,r)},
        \label{eq:mean-contralateral}
\end{align}
when the opportunity set is nonempty, defining
\begin{equation}
    W_{\mathrm{IC}}^{(q,c,r)}=
    \frac{\overline{a}_{\mathrm I}^{(q,c,r)}}
    {\overline{a}_{\mathrm I}^{(q,c,r)}+
     \overline{a}_{\mathrm C}^{(q,c,r)}}.
    \label{eq:wic-cgc}
\end{equation}
when both sets are nonempty and the denominator is positive. This analogue of
the weighted GC ratio \citep{chen2023granger} measures lateral concentration,
not synaptic validity; a single edge can yield a value of one, so density and
edge count are also reported. Replacing $a_{ij}$ by adjacency defines binary
$W_{\mathrm{IC}}^{\mathrm{bin}}$, which differs from the published weighted
statistic.

For validated rostrocaudal positions $z_i$ (smaller is more rostral) and
side labels $s_i$, define
$\mathcal P_F=\{(i,j):s_i=s_j,\ z_i<z_j\}$ and
$\mathcal P_R=\{(i,j):s_i=s_j,\ z_i>z_j\}$ among eligible nonself pairs.
The forward and reverse opportunity-normalized means are
$\bar a_F=|\mathcal P_F|^{-1}\sum_{\mathcal P_F}a_{ij}$ and
$\bar a_R=|\mathcal P_R|^{-1}\sum_{\mathcal P_R}a_{ij}$, and
$W_{\mathrm{RC}}=\bar a_F/(\bar a_F+\bar a_R)$. A value of 0.5 indicates
equal forward and reverse means. The ratio is undefined if an opportunity
set is empty or the denominator zero. Binary summaries substitute adjacency
for retained scores.

The paired comparison is
\begin{equation}
    \Delta W_{\mathrm{IC}}^{(c,r)}=
    W_{\mathrm{IC}}^{(\mathrm{rise},c,r)}-
    W_{\mathrm{IC}}^{(\mathrm{fall},c,r)}.
    \label{eq:delta-wic}
\end{equation}
We summarize $\Delta W_{\mathrm{IC}}$ by recording. F3T1 and F3T2 share a fish, leaving two independent units and no population
test. Anatomical scores are interpreted with density and null controls;
known-edge analyses also report precision, recall, FPR, density, and edge count.

The tested family contains eligible ordered nonself pairs within each recording,
case, method, and representation. The empirical analysis compared unadjusted
probabilities with within-family BH \citep{benjamini1995fdr}. Anatomical graph
summaries are not mixed with edge probabilities, and edges are not biological
replicates. The legacy selected-frame analyses used $k/B$, where $k$ is the
number of surrogate statistics at least as large as the observed statistic
and $B$ the number of shifts. This fraction can return zero. We compared it
with the add-one estimator $(k+1)/(B+1)$ in a sensitivity analysis. Searching multiple lags still requires multiplicity
control. Biological fastC-GC/fastC-GC* graphs remain causal structures among observed
ROIs under the stated assumptions.

\section{Results}
\label{sec:results}

We first evaluate edge recovery against synthetic ground truth, then examine
dynamic scenarios, phase selection, and measurement limits. The motorneuron
analyses assess representation sensitivity in recordings without edge truth.
Cross-method comparisons use common input matrices and time axes; the
experiment-specific units and lag settings are summarized in
Table~\ref{tab:experiment-map}.

\subsection{fastC-GC/fastC-GC* static synthetic benchmark with known ground truth}
\label{subsec:validation-results}

The static grid tested the rise--fall comparison over ten independently
generated networks, five observation conditions, and ten evaluation replicates per
condition. We averaged replicates and conditions within each network, making
network realization the uncertainty unit ($n=10$). Rise and fall were
rectified increments on the complete time axis.

\begin{figure}[htbp]
    \centering
    \includegraphics[width=\linewidth]{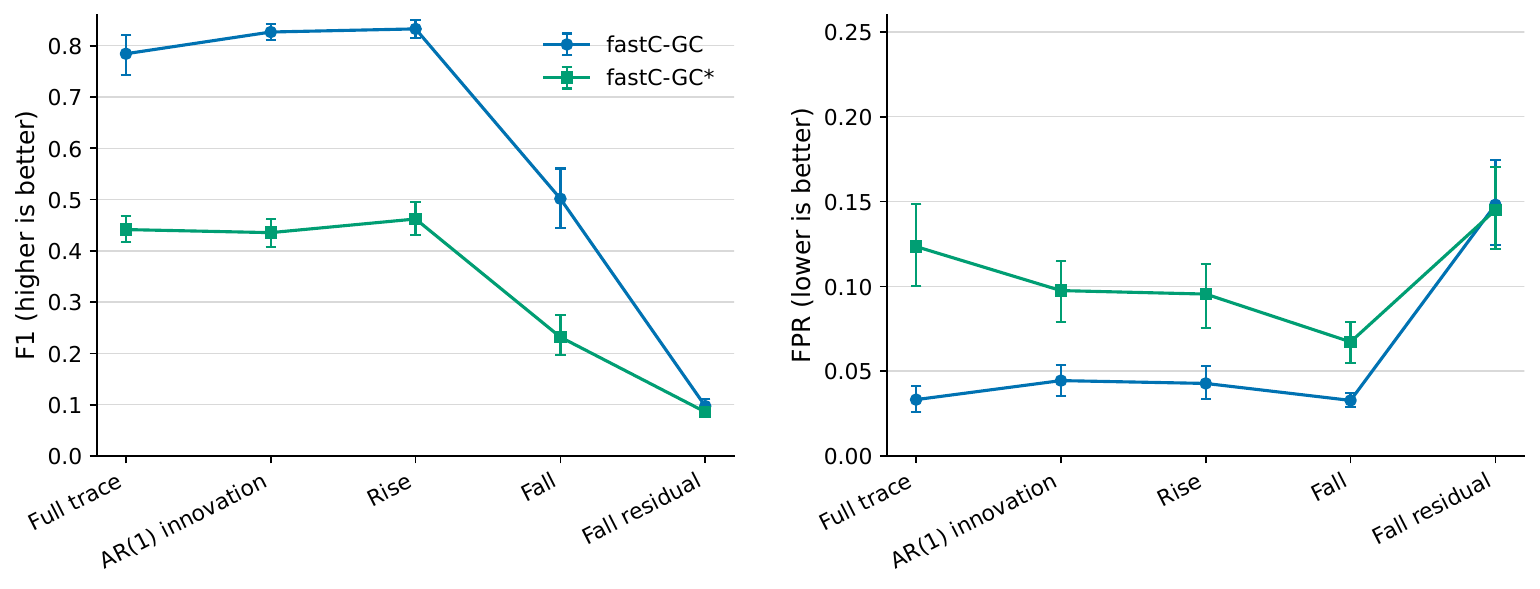}
    \caption{fastC-GC/fastC-GC* static representation benchmark on the separate evaluation set.
    Points are means across ten independent network realizations; error bars are 95\%
    percentile bootstrap intervals.  Seeds and observation conditions were
    averaged within a network before interval estimation. Higher F1 and lower
    FPR indicate better recovery.}
    \label{fig:val-robustness}
\end{figure}

For fastC-GC, mean edge-recovery F1 was 0.833 with rise and 0.502 with fall.
The paired difference was 0.331 (95\% bootstrap interval 0.272--0.388).
For fastC-GC*, the means were 0.462 and 0.232, with a difference of 0.230
(0.206--0.256). Both F1 contrasts had Holm-adjusted $p=0.0078$ across the
four primary representation contrasts. Rise also increased FPR by 0.010
for fastC-GC and 0.028 for fastC-GC*. Figure~\ref{fig:val-robustness} shows this
recovery--FPR trade-off alongside the other representations.

This random-network evaluation included only fastC-GC and fastC-GC*. PCMCI+ and
VAR-Granger were evaluated in 20-replicate experiments with fixed dynamic
topologies. Combining their values with the random-network grid would mix
different designs and uncertainty units, so the four-method comparison is
reported separately below.

The rise advantage over full trace and AR(1) innovation was smaller:
the F1 differences were 0.048 and 0.006 for fastC-GC, and 0.021 and 0.027 for
fastC-GC*. Under shared input, fastC-GC* rise recall was 0.112 below fall;
the other nine algorithm--condition combinations favored rise.
OASIS graph F1 was 0.834 for fastC-GC and 0.459 for fastC-GC*, under the same
inference settings as the other static representations. These
descriptive comparisons do not identify rise as the best input overall.

In the separate event-detection task, MAD$\times3$ calibration and a two-frame
matching tolerance gave OASIS recall/precision/F1 of 0.979/0.151/0.253,
compared with 0.892/0.152/0.253 for AR(1) innovation. The OASIS median timing
error was zero frames. Calibration used the first quarter of each evaluation
trace, but the exported event scores cover the full trace, including that
prefix; they are not wholly held-out detection estimates. High event recall
coexisted with low event precision and did not imply high graph accuracy.

\subsection{Matched dynamic, confounding, and falsification analyses}

\begin{figure}[htbp]
    \centering
    \includegraphics[width=\linewidth]{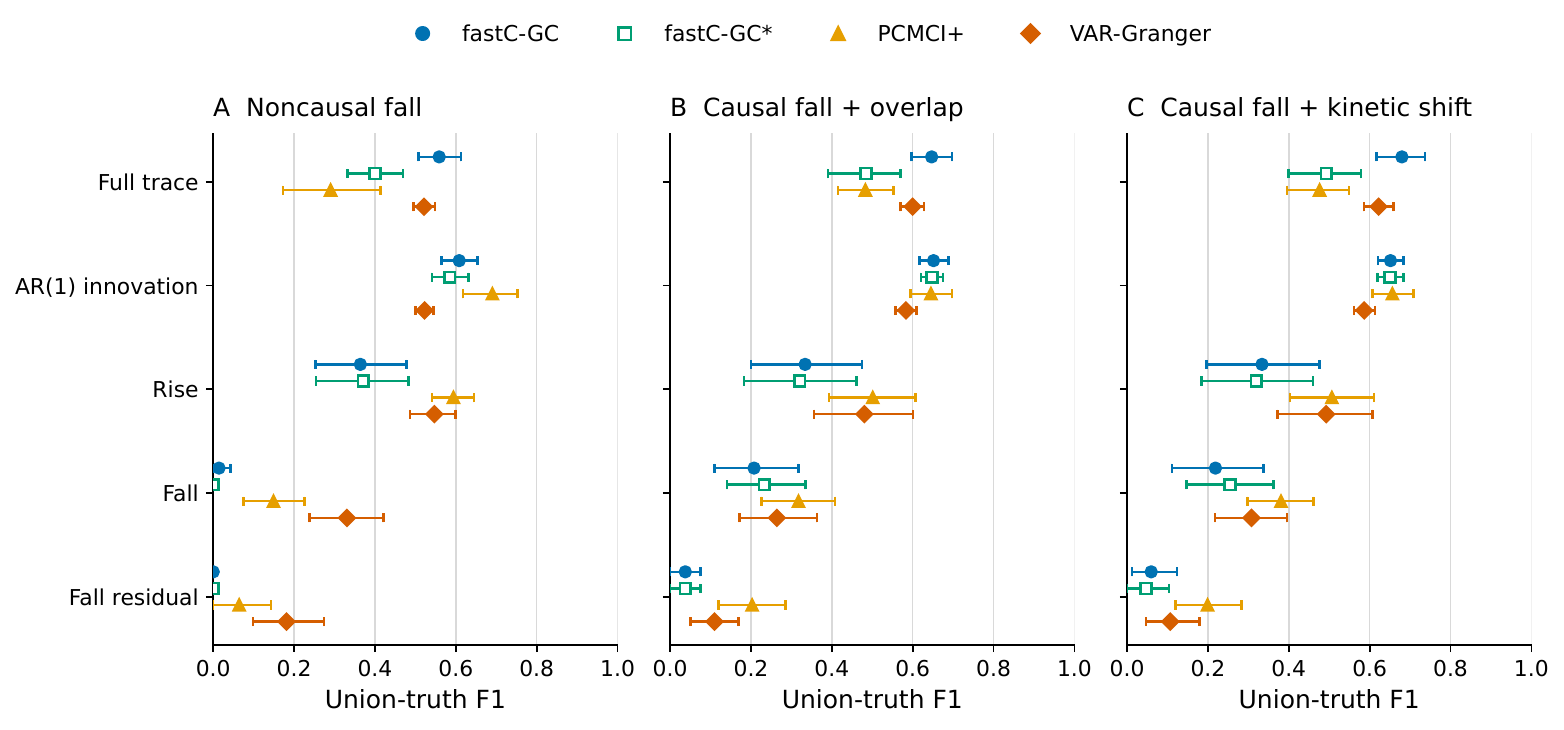}
    \caption{Matched dynamic recovery. Points are mean union-truth F1 and
    horizontal bars are 95\% percentile bootstrap intervals over 20 paired
    replicates. A has noncausal falls; B adds overlapping causal fall propagation;
    C adds kinetic misspecification. All methods received the same full-axis
    inputs at physical lag one; fastC-GC/fastC-GC* used depth one. The episode-specific
    topology sequence and its union truth are fixed across replicates within each
    scenario; B and C share the declared rise and fall graphs but
    differ in observation kinetics and phase overlap. Intervals show stochastic
    variation conditional on each scenario rather than variation across
    network structures.}
    \label{fig:matched-dynamic-recovery}
\end{figure}

The matched dynamic benchmark asked whether the static rise advantage persisted
across episode-specific graphs and overlapping transient phases. The declared
topology sequence and its union truth were held fixed across 20 paired replicates,
a common physical time axis, maximum lag one, and identical inputs for all four
methods. Mean union-truth F1 depended jointly on representation, method, and
scenario. No representation dominated all twelve method--scenario
combinations (Figure~\ref{fig:matched-dynamic-recovery}).

Only nine of the 90 paired between-method F1 contrasts survived Holm
correction, and the significant comparisons changed with scenario and
representation. Increasing the fastC-GC/fastC-GC* conditioning depth from one to two or
three yielded no corrected F1 gain across 60 union-truth contrasts. Fourteen
FPR contrasts did survive, all as reductions. Deeper conditioning therefore
removed some false positives without improving overall recovery and should not
be selected from the evaluation data \citep{adedayo2026conditioning}.

Targeted checks with PCMCI+ and VAR-Granger pointed to temporal resolution as a
more consistent boundary. In one representative rise dataset, both methods
reached F1 1.000, compared with a cyclic-null mean of 0.014 (99 shifts;
adjusted $p=0.02$). This was a dataset-level calibration check, not a population
result. Increasing the downsampling factor from one to three reduced mean F1
from 0.961 to 0.149 for PCMCI+ and from 0.967 to 0.542 for VAR-Granger (both
adjusted $p=0.0008$). Increasing simulated noise from 0.02 to 0.20 produced no
corrected change in the same sweep. Under these tested conditions, loss of
temporal resolution was the clearer failure boundary.

\begin{figure}[htbp]
    \centering
    \includegraphics[width=\linewidth]{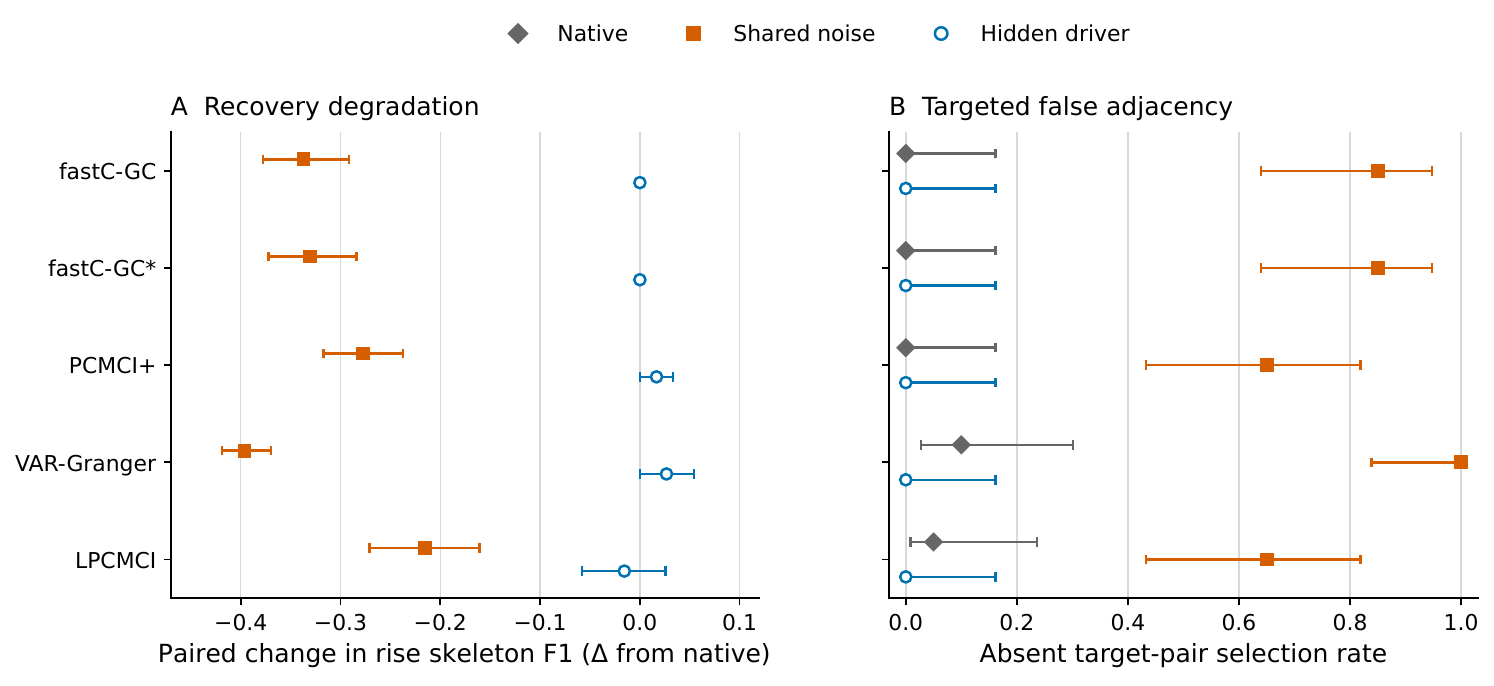}
    \caption{Confounding sensitivity for rise inputs over 20 paired replicates.
    Left: paired change in lagged-skeleton F1 from native observations;
    horizontal bars are 95\% paired-bootstrap intervals and negative values
    denote degradation. Right: selection rate of the absent adjacency between
    the two observed nodes targeted by the hidden driver; horizontal bars are
    95\% Wilson binomial intervals. All methods received identical observed
    matrices; LPCMCI orientations are not compared.}
    \label{fig:confounding-sensitivity}
\end{figure}

\paragraph*{Confounding sensitivity.}
The confounding experiment separated two mechanisms that are easily conflated:
a measurement component shared across observed ROIs and a lagged hidden common
cause. Shared observation noise reduced rise-skeleton F1 for all five methods,
with Holm-adjusted $p=0.01$ in every paired contrast. The mean reduction ranged
from 0.215 for LPCMCI to 0.396 for VAR-Granger. The lagged hidden driver, by
contrast, caused no corrected degradation and never induced the targeted absent
adjacency. Shared noise selected that same adjacency in 65--100\% of replicates
(Figure~\ref{fig:confounding-sensitivity}). The experiment identifies a
shared-noise failure in this topology. It does not demonstrate a general
LPCMCI advantage or establish robustness to latent confounding; the LPCMCI
values also come from a lossy lagged-skeleton projection of its retained
partial ancestral graph.

\paragraph*{Representation falsification.}
The first falsification asked whether discarding negative innovations created
an apparent recovery gain. No signed-versus-rectified innovation F1 contrast
survived Holm correction for any method or simulation condition. In the rebound
condition, fastC-GC changed inhibitory- and rebound-lag recall by $+0.375$ and
$-0.375$, respectively (both Holm-adjusted $p=0.024$). This shift concerns the
localization of a lag, not recovery of an inhibitory edge sign.

\begin{figure}[htbp]
    \centering
    \includegraphics[width=\linewidth]{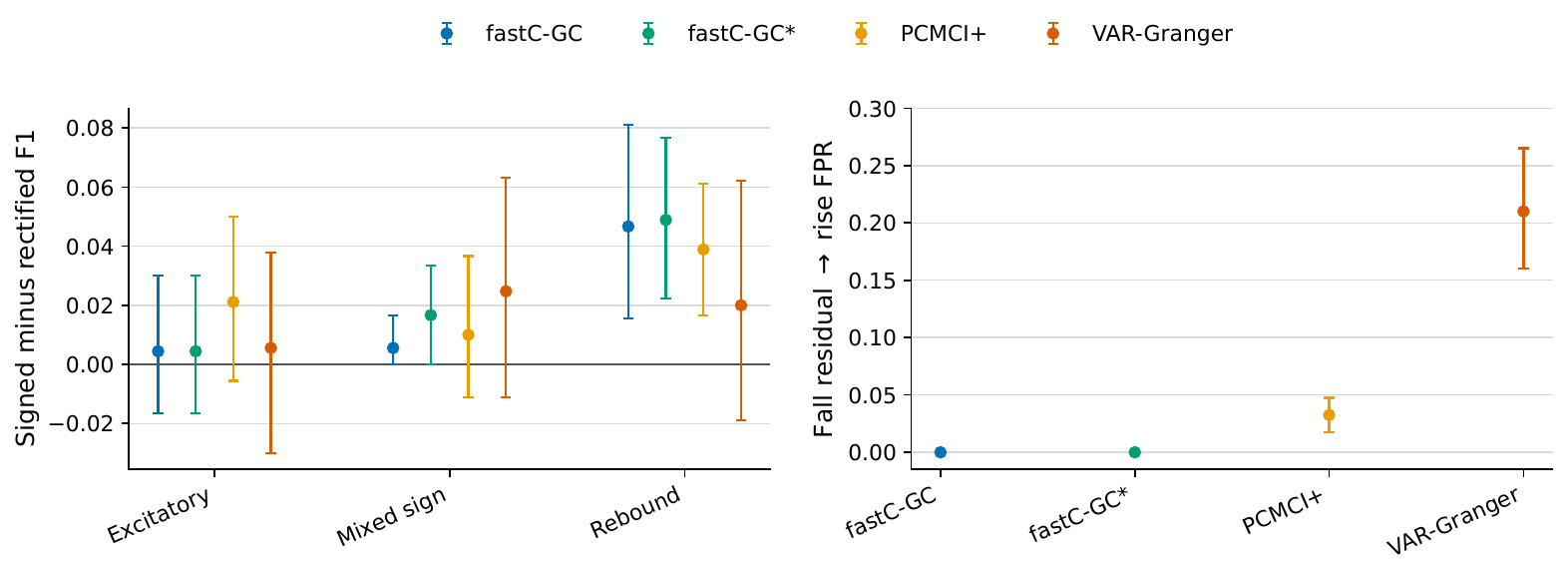}
    \caption{Representation-bias checks over 20 paired simulation replicates.
    Left: paired F1 difference between signed AR(1) innovation and its
    nonnegative projection; intervals are 95\% percentile bootstrap intervals.
    Right: mean FPR for source fall residuals tested against later
    target rises under the declared empty Dynamic-A cross-phase truth; bars
    are 95\% percentile bootstrap intervals over the same 20 replicates.}
    \label{fig:representation-falsification}
\end{figure}

The second falsification used an explicitly empty cross-phase truth in Dynamic
A. Mean fall-residual-to-rise FPR was 0 for fastC-GC and fastC-GC*, 0.033 for PCMCI+,
and 0.210 for VAR-Granger (Figure~\ref{fig:representation-falsification}). All
four methods received the same cross-representation channel, but a retained
relation still has the meaning given by that method's own conditioning system.
This is a false-positive diagnostic. No matched positive-control experiment
established sensitivity to a true fall-residual-to-rise effect; low FPR in this
channel therefore cannot establish that such effects would be detected.

The corresponding motorneuron checks remain descriptive because neither signed
edge truth nor cross-phase edge truth is available. Signed innovation increased
mean density over rectification by 0.016, 0.048, 0.001, and 0.140 for fastC-GC,
fastC-GC*, PCMCI+, and VAR-Granger, respectively; the intervals excluded zero only
for fastC-GC* and VAR-Granger. Mean fall-residual-to-rise densities were 0.028,
0.002, 0.069, and 0.103 in the same order. These differences show sensitivity
to representation. They do not measure inhibitory or rebound recovery.

\subsection{fastC-GC threshold sensitivity and onset-detector calibration}
\label{subsec:threshold-smoothing-sensitivity}

\begin{figure}[htbp]
    \centering
    \includegraphics[width=\linewidth]{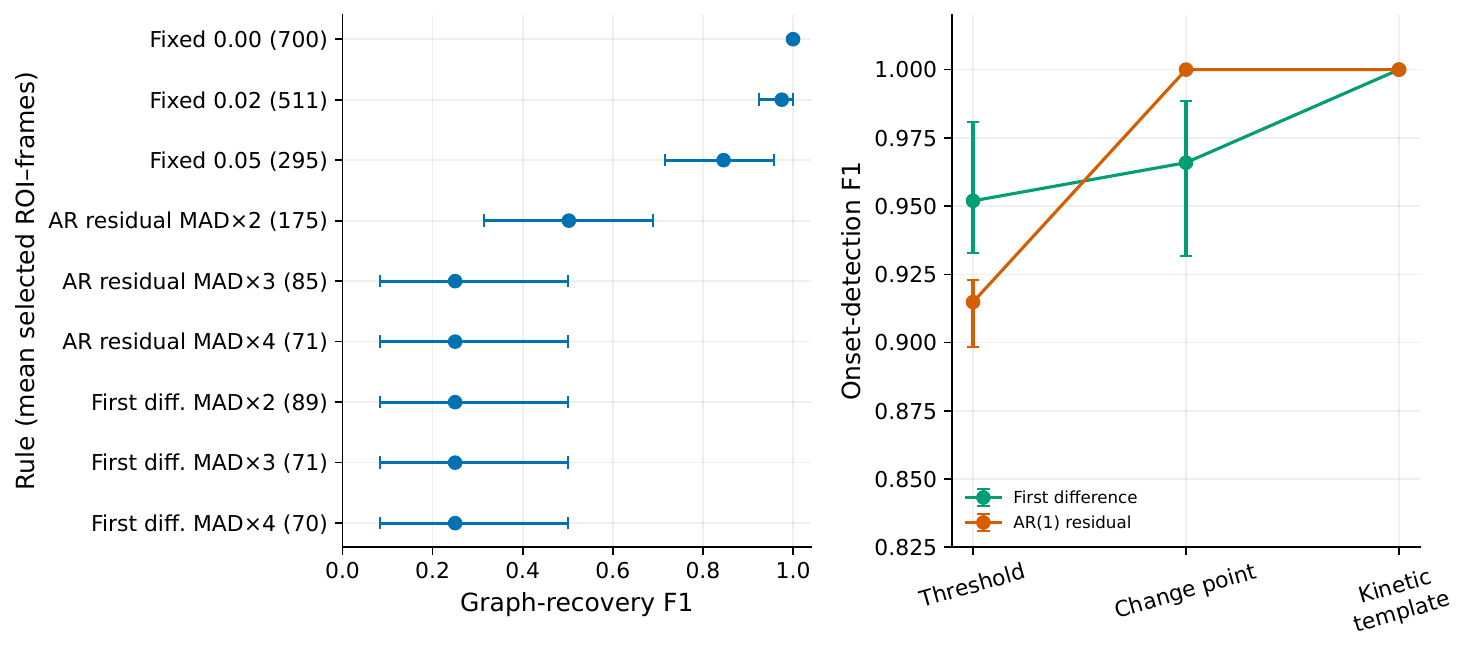}
    \caption{Threshold calibration and onset localization in the
    synthetic calibration experiment. The left panel relates
    selected ROI--frame support to fastC-GC graph recovery; points are means across
    eight replicates with 95\% bootstrap intervals. The right panel compares onset
    detectors under two calibration rules in traces with six event ROIs and
    two null ROIs. It does not compare causal algorithms.}
    \label{fig:calibration-and-onset}
\end{figure}

The calibration experiment showed how quickly thresholding can exchange sample
support for a smaller set of retained events. With $\delta=0$, fastC-GC selected a mean
of 700.4 ROI--frames and recovered both edges. Fixed thresholds of 0.02 and 0.05
selected 510.6 and 295.3 ROI--frames and reduced F1 to 0.975 and 0.846. The
AR-residual MAD$\times2$ rule retained 174.9 samples and reached F1 0.502. All
stricter AR-residual rules and all first-difference MAD rules reached F1 0.250
with only 69.6--88.9 selected samples. Figure~\ref{fig:calibration-and-onset}
shows this support--recovery trade-off. These threshold results apply to the tested fastC-GC simulations: PCMCI+ and VAR-Granger were not fitted in it, and the onset
panel fits no causal graph at all.

The single-recording F3T1 unsmoothed fluorescence sweep showed a similar sensitivity at
5000 shifts. Absolute thresholds from 0.01 to 0.05 retained 26--28 fastC-GC rise
edges and 27--31 fastC-GC* rise edges, close to the zero-threshold counts of 27 and
30. MAD$\times3$ retained only 7 and 8, and every fall graph was empty. This
one recording cannot identify an empirical optimum.

The separate onset-localization task was more favorable. For threshold,
change-point, and kinetic-template detectors, first-difference calibration gave
F1 values of 0.952, 0.966, and 1.000; AR-residual calibration gave 0.915,
1.000, and 1.000. Mean median timing error stayed below one frame except for
AR-residual thresholding, where it was 4.25 frames. These simple simulated
traces show that onset localization can succeed under controlled conditions.
They do not select a detector for the biological recordings.

\subsection{fastC-GC/fastC-GC* episodic event-selection benchmark}
\label{subsec:dynamic-validation-results}

The episodic benchmark tested a different use of the rise representation. Here,
increments did not replace the full trace at every frame; they selected the
fluorescence samples passed to fastC-GC or fastC-GC*. The benchmark ran 20 replicates of 1500
frames for each algorithm and time mode (Table~\ref{tab:dynamic-a}). Three rise
episodes followed a fixed sequence of episode-specific graphs; their union
was the recovery target. Falling phases had no inter-ROI
propagation. Physical mode preserved frame lags and episode boundaries, whereas
compressed mode ordered selected events in pairwise pseudotime.

\begin{center}
\begin{minipage}{0.92\linewidth}
\centering
\captionof{table}{Episodic event-selection recovery with fixed episode-topology design
(20 replicates). F1 brackets are 95\% percentile intervals from 20,000 replicate-bootstrap
resamples; recall and FPR are replicate means. Full trace and
innovation retain all frames; rise-selected inputs use phase-selected
fluorescence amplitudes.}
\label{tab:dynamic-a}
\manuscripttablefont
\setlength{\tabcolsep}{5pt}
\begin{tabular}{@{}lllrrl@{}}
\toprule
Method & Time axis & Input & Recall & FPR & F1 [95\% interval] \\
\midrule
\multirow{6}{*}{fastC-GC} & \multirow{3}{*}{Compressed} & Rise-selected & 0.433 & 0.239 & 0.427 [0.350, 0.509] \\
 &  & Full trace & 0.733 & 0.539 & 0.493 [0.456, 0.531] \\
 &  & AR(1) innovation & 0.600 & 0.150 & 0.592 [0.501, 0.670] \\
\cmidrule(l){2-6}
 & \multirow{3}{*}{Physical} & Rise-selected & 0.117 & 0.021 & 0.178 [0.093, 0.263] \\
 &  & Full trace & 0.742 & 0.532 & 0.498 [0.463, 0.535] \\
 &  & AR(1) innovation & 0.608 & 0.164 & 0.590 [0.505, 0.666] \\
\midrule
\multirow{6}{*}{fastC-GC*} & \multirow{3}{*}{Compressed} & Rise-selected & 0.200 & 0.121 & 0.216 [0.129, 0.307] \\
 &  & Full trace & 0.592 & 0.346 & 0.483 [0.408, 0.552] \\
 &  & AR(1) innovation & 0.642 & 0.204 & 0.571 [0.469, 0.657] \\
\cmidrule(l){2-6}
 & \multirow{3}{*}{Physical} & Rise-selected & 0.067 & 0.021 & 0.109 [0.043, 0.180] \\
 &  & Full trace & 0.567 & 0.346 & 0.466 [0.389, 0.536] \\
 &  & AR(1) innovation & 0.683 & 0.218 & 0.615 [0.563, 0.661] \\
\bottomrule
\end{tabular}
\end{minipage}
\end{center}

\begin{table}[tbp]
\centering
\caption{Mean FPR in the episodic negative controls (20 replicates). Fall-selected
and residual-fall-selected inputs have empty reference graphs; recall and F1
are therefore omitted.}
\label{tab:dynamic-a-null}
\manuscripttablefont
\begin{tabular}{llrr}
\toprule
Method & Time axis & Fall FPR & Fall-residual FPR \\
\midrule
\multirow{2}{*}{fastC-GC} & Compressed & 0.230 & 0.148 \\
 & Physical & 0.075 & 0.053 \\
\midrule
\multirow{2}{*}{fastC-GC*} & Compressed & 0.163 & 0.000 \\
 & Physical & 0.040 & 0.018 \\
\bottomrule
\end{tabular}
\end{table}

PCMCI+ and VAR-Granger are absent because a standard multivariate fit uses one
common time axis and cannot inherit a different pair-specific selection for
every source and target. Figure~\ref{fig:matched-dynamic-recovery} gives their
matched full-axis results instead.

Reconstructing the selections exposed the cost of preserving physical time. For
rise, the mean pairwise median count fell from 378.6 usable observations in
pseudotime to 28.4 in physical time, a 92.5\% reduction. An AR(1)-adjusted
effective-sample proxy fell from 72.9 to 8.2 (88.8\%). The larger compressed
sample was not a set of adjacent frames: only 12.7\% of its lag-one pairs were
one imaging frame apart, and only 7.0\% remained within the same declared rise
episode. True edges had only 3.65 more usable observations than nonedges in
compressed mode and 4.33 more in physical mode, on average. Alongside this
change in support, fastC-GC rise F1 fell from 0.427 to 0.178 and fastC-GC* rise F1 from
0.216 to 0.109; only the fastC-GC contrast survived Holm correction.

\begin{figure}[htbp]
    \centering
    \includegraphics[width=0.88\linewidth]{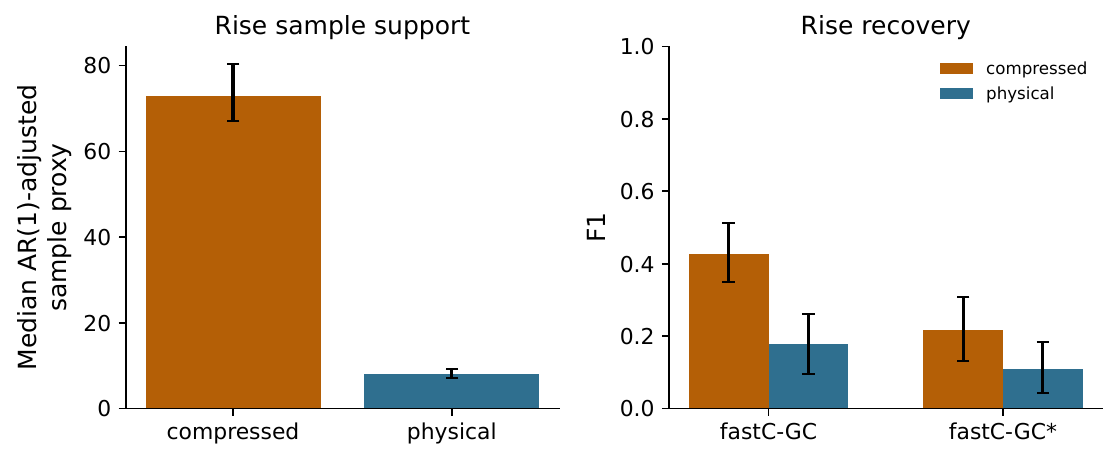}
    \caption{Sample support and rise recovery for fastC-GC and fastC-GC* in the
    episodic event-selection benchmark. The left panel shows the mean across
    simulation replicates of the pairwise median AR(1)-adjusted sample proxy; intervals
    are 95\% replicate-bootstrap intervals. The right panel shows rise
    F1 for each algorithm with the same uncertainty convention. The proxy is
    descriptive and is not an exact number of independent observations.
    PCMCI+ and VAR-Granger are excluded because this benchmark uses
    pair-specific event selections rather than their common full-axis
    estimand.}
    \label{fig:episodic-effective-samples}
\end{figure}

Rise F1 was lower than full trace and AR(1) innovation for both algorithms in
both time modes. AR(1) innovation also exceeded rise in all three matched
full-axis scenarios. Preserving physical time reduced fastC-GC rise recall from
0.433 to 0.117 while also lowering its FPR; fastC-GC* rise recall fell from 0.200 to
0.067. The contrast is not simply a choice between a larger and smaller version
of the same dataset. Pseudotime changes which observations are treated as
neighbors and therefore changes the estimand. Because this benchmark imposed no
fall propagation, its fall results are negative controls rather than evidence
about whether a biological fall can initiate downstream activity.

An eight-replicate extension made the negative control less artificial by adding
three causal fall edges during overlapping phases and, separately, under
misspecified kinetics. At physical lag one, fastC-GC recovered none of these fall
edges. fastC-GC* also recovered none under overlap and reached recall 0.042 under
kinetic misspecification; fall-residual recall remained zero. AR(1) innovation
recovered 0.417--0.521 of the true rise edges, compared with 0.042--0.083 for
rise. Wider within-bout settings at lag two or three and conditioning depth four
also performed poorly: mean F1 ranged from 0.036 to 0.167 for rise, 0 to 0.125
for fall, and 0 to 0.063 for fall residual. These results show low sensitivity
for the tested representation--algorithm combinations. They do not settle the
biological role of falling phases. Figure~\ref{fig:representation-falsification}
reports the separate cross-representation test.

\subsection{Feasibility of a temporal prior}
\label{subsec:temporal-prior-results}

The proposed temporal prior would be useful only if event order reliably
removed implausible orientations. An eight-replicate ablation did not show that
benefit. Relative to unrestricted fastC-GC, mean F1 changed by 0.000 under the hard
rule and by $-0.009$ under soft weighting. The hard mask retained 0.966 of all
candidates and accelerated the analysis by only about $1.3\times$, missing the
declared gates of 0.60 for candidate density and $1.67\times$ for speed.

We next isolated temporal observability without fitting a causal graph. Only 7
of 48 noisy-fluorescence settings passed every gate, and all seven used clean,
homogeneous observations. No setting with stronger independent noise, shared
noise, or heterogeneous decay passed. Across the clean grid, mean direction
accuracy was 1.000 for native events, 0.551 after sampling the latent events,
0.876 for noiseless calcium, and 0.835 for noisy fluorescence. Independent
observation noise reduced accuracy by 0.332 (95\% interval 0.314--0.352) and
increased candidate density by 0.243 (0.235--0.250). These values describe when
event order was observable; they are not causal edge estimates.

The case-D empirical screen yielded no joint passes: 0/54 across all nine
recordings and 0/18 within F3T1, F3T2, and F5T2. The reported empirical graphs
were therefore fitted without a temporal prior.

\subsection{Motorneuron calcium imaging benchmark}

We asked whether representation effects were visible in public GCaMP3
ventral-spinal data
\citep{devicofallani2015hierarchy,chen2023granger}. F3T1,
F3T2, and F5T2 are three recordings from two fish, each with 1000 frames at
4~Hz and 14, 11, or 17 retained ROIs. The archive does not record why these
three were chosen. Cases C and D use the same ROI exclusions and artefact
correction, while D adds smoothing; their contrast therefore isolates
sensitivity to that additional step. The audit of all nine recordings remains
descriptive because the raw movies and several measurement-quality variables
are unavailable (Supplementary Table~\ref{tab:supp-empirical-eligibility}).
Legacy fastC-GC/fastC-GC* fits used physical time, lag one, 1000 shifts,
$\alpha=0.05$, and nominal BH filtering. Here, ``nominal'' refers to uncorrected Monte Carlo fractions; convergence was
not established.

Across the 24 legacy selected-frame graphs, nominal BH filtering reduced mean
edge count from 49.33 to 32.25 and mean density from 0.261 to 0.174. The
representation pattern was not stable: fastC-GC produced denser rise graphs in both
cases, although the difference was small in case D, whereas fastC-GC* produced
denser fall graphs in both cases. Rostrocaudal summaries were likewise
inconsistent. Because F3T1 and F3T2 come from the same fish, the three
recordings represent only two independent animals and do not support a
population test.

The choice of finite-surrogate probability estimator changed a meaningful
minority of the selected-frame graphs. Replacing $k/B$ by the add-one estimate removed 35 of 774 retained
edges and added none. Fourteen of the 24 graphs changed, mean edge count fell
to 30.79, and mean Jaccard agreement with the original graphs was 0.915. At
least 2199, 3639, or 5439 shifts are required to resolve the first BH rank for
11, 14, or 17 ROIs, respectively. These are probability-resolution bounds,
not evidence that a graph has stabilized. Convergence across recordings was not established. A separate three-replicate F3T1 unsmoothed fluorescence check produced similar
mean rise-edge counts at 1000 and 5000 shifts, but agreement was lower for
fastC-GC* than for fastC-GC. Reversed-time and donor fits were also diagnostic checks;
they did not constitute empirical null distributions.

A separate, uncalibrated diagnostic across all nine recordings found no
nominally positive result among 200 rise metric--null comparisons. Re-estimated
graphs showed high overlap, but their mean rise densities ranged from 0.820 to
0.968, so overlap alone could not establish specificity. These comparisons
were uncorrected and placed an across-recording observed mean against
recording-level null values. We therefore do not pool them with the matched BH
graphs or treat them as population evidence.

\begin{figure}[!t]
    \centering
    \includegraphics[width=\linewidth]{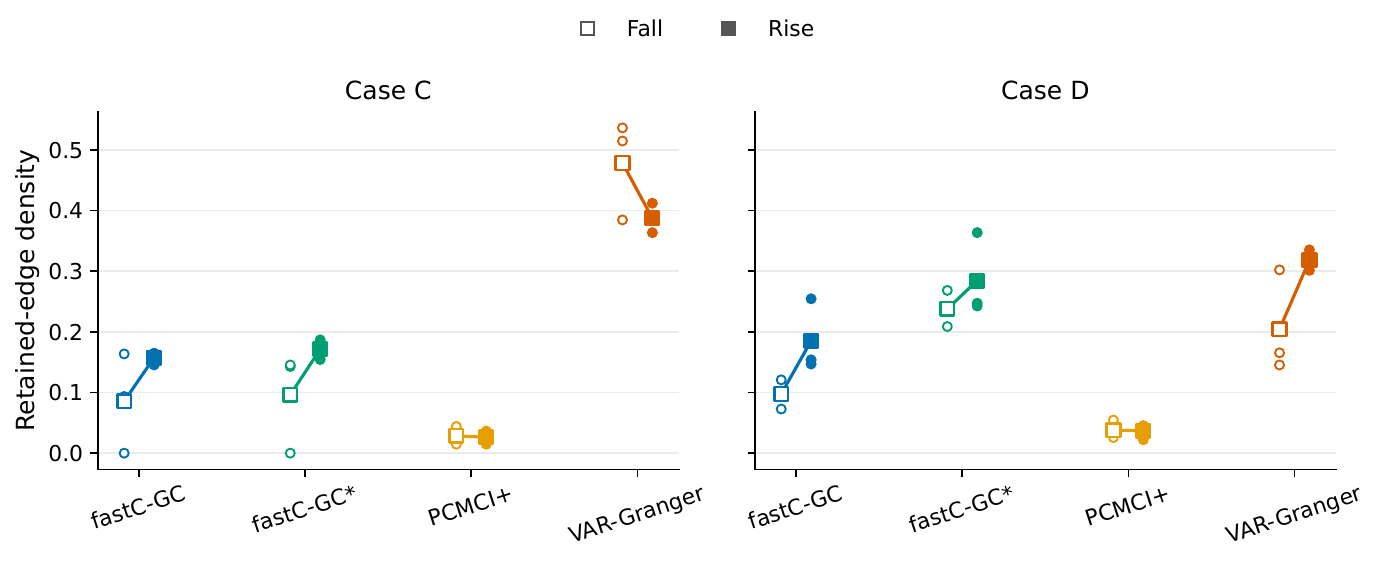}
    \caption{Matched full-axis motorneuron edge density at lag one. Small points
    show three recordings from two fish, squares their means, and segments
    connect fall and rise means. Case C uses corrected unsmoothed fluorescence;
    case D adds smoothing. All methods receive the same rise or fall matrix.
    Edge density is descriptive because biological edge truth is absent.}
    \label{fig:empirical-matched-learners}
\end{figure}

When every method received the same full-axis rise or fall matrix, retained-edge
density depended strongly on the method. Across recordings, PCMCI+ densities
ranged from 0.015 to 0.055, whereas VAR-Granger densities ranged from 0.145 to
0.536 (Table~\ref{tab:empirical-rise-fall-summary}). Rise was denser than fall
for both fastC-GC variants in both preprocessing cases. VAR-Granger instead favored
fall in case C, and PCMCI+ changed little between the two representations. The
F5T2 case-C fall graph was empty for both fastC-GC variants.
Figure~\ref{fig:empirical-matched-learners} summarizes the recording-level
densities. Edge-level accuracy cannot be evaluated in these recordings.

Table~\ref{tab:empirical-rise-fall-summary} quantifies the patterns visible in
the connectivity plates. In case C, rise/fall density was 0.157/0.086 for fastC-GC,
0.171/0.096 for fastC-GC*, 0.026/0.029 for PCMCI+, and 0.387/0.479 for
VAR-Granger. Thus, the fastC-GC variants retained more rise edges, PCMCI+ remained
sparse in both representations, and VAR-Granger was both denser and weighted
toward fall. The corresponding $W_{\mathrm{IC}}$ values were 0.990/0.801,
0.992/0.812, 1.000/0.866, and 0.920/0.653. These high ratios show that retained
edges were concentrated within spinal sides, but $W_{\mathrm{RC}}$ remained
between 0.491 and 0.629 and did not provide a consistent rostrocaudal ordering.
The fastC-GC and fastC-GC* fall ratios average the two nonempty recordings, as marked
by the dagger in the table.
Case D smoothing changed the densities but not in one common direction: rise
remained denser for both fastC-GC variants, PCMCI+ stayed nearly unchanged, and
VAR-Granger switched to a denser rise graph. The connectivity plates show the
recording-specific edges underlying these averages.

The connectivity plates use one shared method label per row and a common
legend. Rows show fastC-GC, fastC-GC*, PCMCI+, and conditional VAR-Granger;
columns show full trace, rise, fall, and the cross-representation
fall-residual-to-rise diagnostic. Full trace means the complete fluorescence
input; it is not the union of the rise and fall graphs. Full, rise, and fall panels fit one representation at both source and target;
the cross-phase panel tests source fall residuals against target rises.

Odd neurons (blue labels) and even neurons (orange labels) denote the two
spinal sides. Black arrows are ipsilateral and gray arrows are contralateral.
Red, blue, and purple nodes indicate net ipsilateral sources, receivers, and
approximately balanced nodes, respectively. Node size scales with this
imbalance, and arrow width reflects the retained method-native score normalized
within each panel. Node sizes and arrow widths are interpreted within panels;
their scales differ across methods and representations.

\begin{figure}[!t]
\centering
\includegraphics[width=\linewidth]{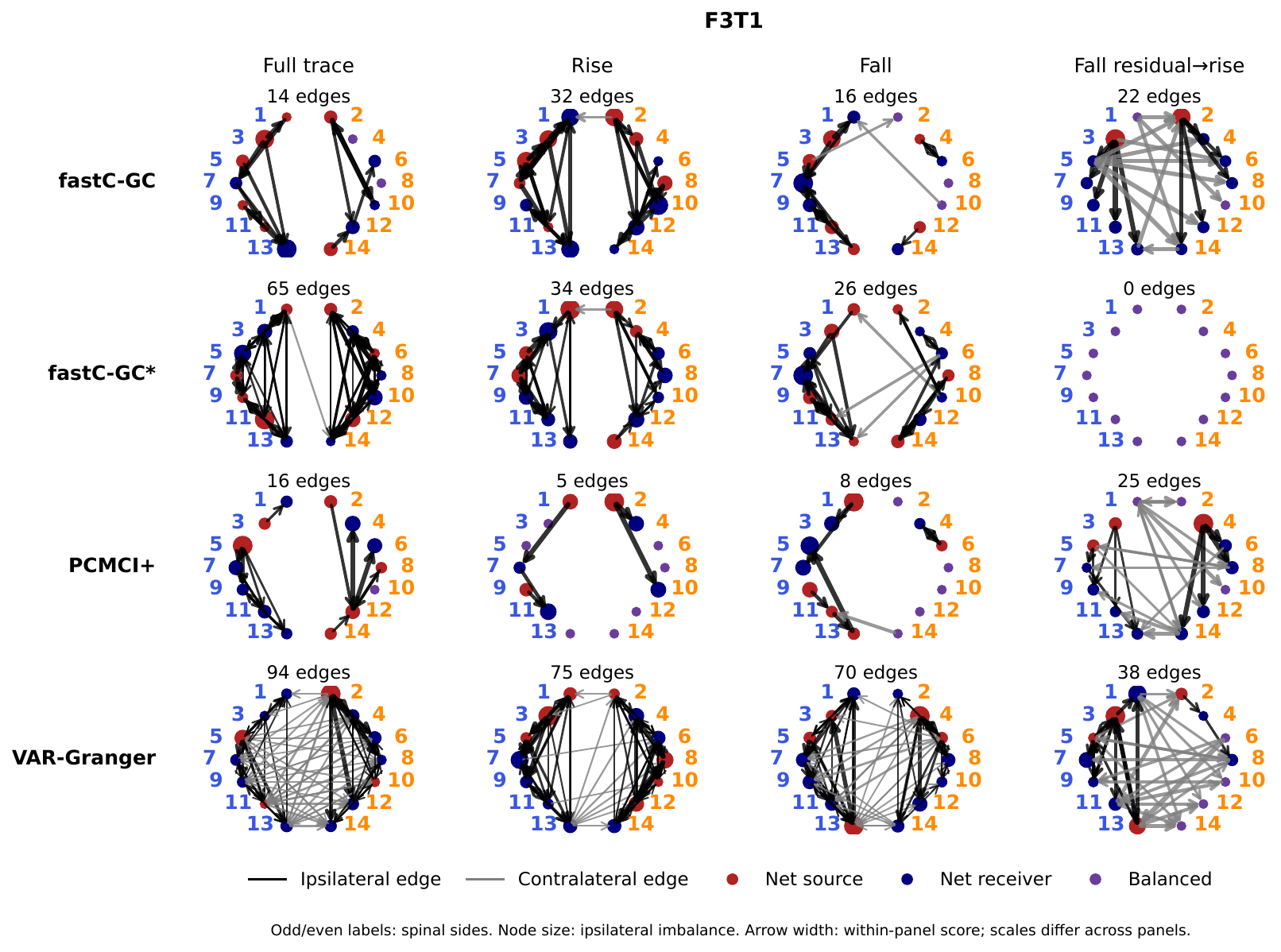}
\caption{Case-C F3T1 connectivity. Columns show full trace, rise increments,
fall increments, and source-fall-residual-to-target-rise. Edge counts refer
to retained directed links. Colors identify ipsilateral/contralateral links
and net source/receiver balance.
Node size shows ipsilateral flow imbalance, and arrow widths are normalized
within each panel. Biological edge accuracy is unknown.}
\label{fig:empirical-connectivity-f3t1}
\label{fig:empirical-connectivity-f3t1-fall}
\end{figure}

\begin{table}[htbp]
    \centering
    \caption{Matched full-axis motorneuron graph summaries. Each cell averages
    three recordings from two fish; every method received the same rise or
    fall matrix at maximum lag one. $W_{\mathrm{IC}}$ and $W_{\mathrm{RC}}$
    use binary retained edges. Anatomical scores average the recordings with a
    nonempty graph; $^\dagger$ marks $n=2$ rather than three.}
    \label{tab:empirical-rise-fall-summary}
    \manuscripttablefont
    \begin{tabular*}{0.85\textwidth}{@{\extracolsep{\fill}}llrrrrrr@{}}
        \toprule
        & & \multicolumn{3}{c}{Case C} & \multicolumn{3}{c}{Case D} \\
        \cmidrule(lr){3-5}\cmidrule(lr){6-8}
        Method & Input & Density & $W_{\mathrm{IC}}$ & $W_{\mathrm{RC}}$
        & Density & $W_{\mathrm{IC}}$ & $W_{\mathrm{RC}}$ \\
        \midrule
        \multirow{2}{*}{fastC-GC}
          & Rise & 0.157 & 0.990 & 0.515 & 0.185 & 1.000 & 0.536 \\
          & Fall & 0.086 & 0.801$^\dagger$ & 0.629$^\dagger$ & 0.098 & 1.000 & 0.583 \\
        \midrule
        \multirow{2}{*}{fastC-GC*}
          & Rise & 0.171 & 0.992 & 0.491 & 0.285 & 0.991 & 0.490 \\
          & Fall & 0.096 & 0.812$^\dagger$ & 0.512$^\dagger$ & 0.238 & 0.996 & 0.508 \\
        \midrule
        \multirow{2}{*}{PCMCI+}
          & Rise & 0.026 & 1.000 & 0.583 & 0.037 & 1.000 & 0.533 \\
          & Fall & 0.029 & 0.866 & 0.571 & 0.038 & 1.000 & 0.579 \\
        \midrule
        \multirow{2}{*}{VAR-Granger}
          & Rise & 0.387 & 0.920 & 0.514 & 0.318 & 0.981 & 0.468 \\
          & Fall & 0.479 & 0.653 & 0.550 & 0.204 & 0.886 & 0.547 \\
        \bottomrule
    \end{tabular*}
\end{table}

The OASIS sensitivity analysis preserved this broad dependence on method. At
maximum lag three, mean density for event/denoised outputs was 0.057/0.048 for
PCMCI+, 0.276/0.270 for VAR-Granger, 0.166/0.172 for fastC-GC, and 0.161/0.250 for
fastC-GC*. Across the eight method--output combinations, binary
$W_{\mathrm{IC}}$ ranged from 0.958 to 1.000 and $W_{\mathrm{RC}}$ from 0.505
to 0.708 (Supplementary Table~\ref{tab:supp-empirical-oasis}). The common
matrices and lag cap make graph summaries comparable within this analysis.
They cannot be pooled with
the lag-one rise--fall analysis, and selection among three lags for fastC-GC/fastC-GC*
was not included in the multiplicity family. OASIS is a descriptive
preprocessing control.

\section{Discussion}
\label{sec:discussion}

The static rise--fall comparison supports a limited representation claim:
rising increments improved edge-recovery F1 for both fastC-GC variants while
increasing FPR. Comparisons against full trace, AR(1) innovation, and OASIS
were closer, and the matched dynamic experiments did not yield a consistent
ranking across methods and scenarios. The benefit therefore depends on what
information the alternative representation retains and on the temporal
structure of the simulated activity. Increasing conditioning depth reduced
some false positives without corrected F1 gains.

The distinction between increments and selected fluorescence amplitudes
explains an additional source of variation. A full-axis increment keeps the
original observation grid. Phase selection reduces the samples available for
lagged fitting, and compressed pseudotime changes which observations count
as neighbors. In the episodic benchmark, enforcing physical lags removed
92.5\% of the median usable rise samples. Physical frame time should remain
the primary basis for interpreting a delay; a compressed-event analysis
requires a separate account of its physical gaps and effective support.
The present comparisons do not isolate selection or collider bias across a
factorial range of event rates and episode structures.

Shared observation noise degraded lagged-skeleton recovery and frequently
created an absent adjacency. The tested hidden common driver did not cause
the same degradation, including with LPCMCI. That finding is restricted to
the declared episode-topology design, linear tests, and the lossy skeleton
projection used for comparison. Other driver strengths, delays, or
nonlinearities remain untested. In the empty cross-phase diagnostic, low
fall-residual-to-rise FPR measures false-positive behavior; without a matched
positive control, sensitivity to a real cross-phase effect is unknown.
The weak recovery in the separate causal-fall experiments reinforces the
need to evaluate that sensitivity before recommending the test for routine use.

Thresholding introduces a related loss of support. The stricter MAD rules
removed samples and reduced recovery in the tested synthetic and F3T1
analyses. Change-point and kinetic-template detectors localized simple
simulated onsets accurately, but their performance does not establish event
truth in biological recordings. Static innovation used simulator-specified
decay, whereas the matched analyses estimated it; this difference limits
comparisons across benchmark families. The static event-detection scores
also include calibration frames.

The motorneuron results show how method and preprocessing affect a biological
graph. Common inputs produced sparse PCMCI+ graphs and denser VAR-Granger
graphs; fastC-GC* also changed substantially between OASIS event and denoised
outputs. Ipsilateral concentration did not resolve these differences.
Biological accuracy remains unknown because the study contains only two
fish and no edge-level reference. The archived selected-frame fits lacked
recording-wide surrogate convergence checks, and the OASIS best-lag search
was outside its multiplicity family. The empirical temporal screen passed
no joint setting, so no onset-order prior was imposed.

Joint fluorescence--connectivity models can carry event-time uncertainty
into graph estimation \citep{mishchenko2011bayesian}. Deconvolution provides
model-based activity estimates
\citep{vogelstein2009spike,friedrich2017oasis}, whose accuracy depends on the
recording regime \citep{theis2016benchmarking}. Point-process models offer
another account of directed event dependence \citep{gerhard2013successful}.
These approaches warrant comparison with the fixed-preprocessing design
used here. Such a comparison would need the same observation models,
physical delays, and reference edges to attribute a difference to the
inference method.

The proposed calibration protocol in
Supplementary Section~\ref{sec:supp-proposed-protocol} describes a future
application workflow. The archived empirical analyses did not verify every
measurement condition in that protocol. Further validation needs matched
cross-phase positive controls, broader hidden-driver topologies, explicit
lag-selection adjustment, surrogate convergence across recordings, and
additional animals with independent event or connectivity references.

\section{Conclusions}
\label{sec:conclusions}

Rise increments improved recovery over fall increments in the static fastC-GC/fastC-GC*
benchmark, with higher false-positive rates. Their advantage varied across
dynamic scenarios and comparisons with full trace or kinetics-aware inputs.
Phase selection reduced contiguous observations, while compressed pseudotime
changed the physical meaning of a lag. The zebrafish analyses demonstrate
sensitivity to representation and method; biological accuracy remains
unknown. Rise-based inference should therefore report its physical timing and
sample support alongside matched full-trace and kinetics-aware controls.
Further validation requires calibrated testing, broader simulated topologies,
and recordings with independent reference information.

\backmatter

\bmhead{Supplementary information}

The appendices provide implementation details, conditioning-depth analyses,
calibration results, temporal-prior analyses, empirical
sensitivities, and the assumptions governing interpretation.

\section*{Statements and Declarations}

\bmhead{Funding}
No funding was received for this study or its publication.

\bmhead{Ethics Approval}
No new animal or human experiments were conducted. This computational study
reanalyzed previously published, publicly archived zebrafish data. The original
motorneuron procedures were approved by the Institutional Ethics Committee at the
Institut du Cerveau et de la Moelle \'{e}pini\`{e}re, as reported in the source study
\citep{devicofallani2015hierarchy}. Ethics approval for the original hindbrain
recordings is described by \citet{severi2018hindbrain}.

\bmhead{Consent to Participate}
Consent to Participate declaration: not applicable. This computational study
used previously published zebrafish recordings and involved no human participants.

\bmhead{Consent for Publication}
Not applicable. This study contains no individual human participant data.

\bmhead{Data Availability}
The processed zebrafish data accompanying the reanalysis of
\citet{chen2023granger}, including motorneuron recordings originally reported by
\citet{devicofallani2015hierarchy}, are available from Zenodo under
DOI~\href{https://doi.org/10.5281/zenodo.6774389}{10.5281/zenodo.6774389}.
Frozen result inputs used to reproduce the reported summaries and figures are
included in the accompanying reproducibility supplement.

\bmhead{Code Availability}
The source code for this study is available at
\url{https://github.com/adedayoas91/calcium-transient-rising-flanks}.
The accompanying reproducibility supplement provides analysis settings and
scripts for reaggregation and figure reproduction.

\bmhead{Competing Interests}
The author declares no competing interests.

\bmhead{Author Contributions}
S.A.A. conceptualized the study, conducted the analyses, and wrote and revised
the manuscript. The author approved the submitted version.

\begin{appendices}

\section{Rising-flank fastC-GC implementation}
\label{sec:supp-implementation}

The calcium adapter supplies representations, event lag modes, eligibility
tracking, thresholds, and discontinuity handling to fastC-GC/fastC-GC*.
The fast algorithms build on the c-GC/c-GC* framework
\citep{adedayo2025reexamining}; their general derivation belongs to the
fast-method reference \citep{adedayo2026fastcgc}. It records masked pairs as skipped and does not
model latent confounding.

\subsection{Calcium representations and event modes}

All representations are formed on the original frame axis. Full trace, rise,
fall, AR(1) innovation, and fall residual are defined in
Equations~\eqref{eq:full-trace}, \eqref{eq:rise}, \eqref{eq:fall},
\eqref{eq:ar-innovation}, and \eqref{eq:fall-residual}. Static persistence is simulator-specified; matched representations use
Equation~\ref{eq:decline-fit}. Neither comparator is OASIS. For event representation
$q\in\{\mathrm{rise},\mathrm{fall},\mathrm{fallres}\}$, ROI $i$ supplies
$\mathcal{I}^{(q)}_i=\{t:X^{(q)}_{i,t}>0\}$ with
$\widetilde{\mathbf{Y}}$. Correlations use trace amplitudes at selected frames,
not increments. Compressed mode orders selected events; physical mode retains
original source and target frame lags and can enforce common segments.

In a full-axis analysis,
the rise value itself is the input at frame $t$. In an event-selection analysis,
the rise only decides whether a frame is retained; the correlation is then
computed from $\widetilde{Y}$ at the selected frames. The two procedures can
therefore produce different results even when they begin with the same trace
and threshold.

For each candidate source ROI $a$ and target ROI $b$, and independently for
each tested lag row, compressed event mode computes
\begin{equation}
    \mathcal{I}_{ab}^{(q)}
      = \mathcal{I}^{(q)}_a\cap \mathcal{I}^{(q)}_b
      = \{t_0<t_1<\cdots<t_{M_{ab}-1}\}.
    \label{eq:supp-pair-intersection}
\end{equation}
The dependence of $M_{ab}$ on $q$ is suppressed for readability.
It then forms, for every ROI $v$, a compressed sequence specific to that pair
\begin{equation}
    Z_{v,k}^{(ab,q)} =
       \widetilde{Y}_{v,t_k},
       \qquad k=0,\ldots,M_{ab}-1.
    \label{eq:supp-pseudotime}
\end{equation}
For each ordered source--target pair, histories are formed on its compressed
sequence $\mathbf{Z}^{(ab,q)}$, with conditioning depth $p$. Conditioning
ROIs are sampled at the same selected frames. Edge-specific frame sets yield
different sample sizes; $k$ is event pseudotime, not imaging time.

For source $a$ tested at compressed lag $\tau$ and target $b$, with
$1\leq\tau\leq p<M_{ab}$, the tested rows have the form
\begin{equation}
    x_s=Z_{a,s-\tau}^{(ab,q)},\qquad
    y_s=Z_{b,s}^{(ab,q)},\qquad s=p,\ldots,M_{ab}-1.
    \label{eq:supp-compressed-test-pair}
\end{equation}
The compressed path evaluates $|{\rm corr}(x,y)|$ before and after least-
squares conditioning. Constant or insufficient traces yield a null result; permutations
circularly shift the compressed sequence.

Full-axis and selected-frame analyses use different conditioning histories,
as detailed in the separate reproducibility package. The general algorithmic
derivation is given in the fast-method reference \citep{adedayo2026fastcgc}.
When BH is disabled,
the marginal and conditional criteria retain separate $\alpha$ and $\beta$
cutoffs. Best-lag selection and its multiplicity boundary are reported below.

For $k$ exceedances among $B$ surrogates, the add-one correction is
\citep{phipson2010permutation}
\begin{equation}
    \widehat{p}_{\mathrm{MC}}=\frac{k+1}{B+1}
    \label{eq:supp-add-one}
\end{equation}
and is applied before thresholding or BH. Multiple-lag best-lag selection is
outside the BH family; single-lag rise--fall graphs avoid this issue. Analyses
using $k/B$ are described as ``nominally filtered by BH.''

The primary selected-frame analyses imposed no minimum sustained-rise
length; the separate empirical temporal
screen used its stated two-sample run rule. Matched dynamic and confounding
analyses use add-one probabilities. Edge-probability calibration remains
unestablished for the static, episodic, and threshold-calibration analyses.
The experiment-specific settings
are collected in Table~\ref{tab:supp-inference-settings}.

\subsection{Temporal-order prior fitted across episodes}
\label{sec:supp-temporal-prior-method}

Section~\ref{subsec:temporal-prior-screen} defines episode matching, voting,
and the hard mask. Ambiguous matched pairs admit both orientations, whereas
unmatched pairs admit neither; neither state establishes reciprocity or edge
absence. With a unit beta pseudocount, the soft arm retains every fit and uses
the FDR weight
\begin{equation}
    w_{ij}=\frac{2(1+n_{ij})}{2+n_{ij}+n_{ji}}.
    \label{eq:supp-temporal-prior-weight}
\end{equation}
This is not a posterior causal probability. Four episodes trained and four
evaluated the prior before folds were swapped; the resolvability map used the
state estimator without a causal algorithm. The empirical screen followed
Section~\ref{subsec:temporal-prior-screen}. Fewer than four
alternating windows returned no estimate, and null means and 95th percentiles
supported gate counts rather than individual $p$-values or intervals.

\subsection{Discontinuity after event extraction}
\label{sec:supp-implemented-discontinuity}

Selected frames retain their order but omit intervals in which either ROI
fails the event criterion. A compressed lag $\tau$ therefore spans
\begin{equation}
    d_{s,\tau}^{(ab,q)} =
       t_s-t_{s-\tau}.
    \label{eq:supp-physical-delay}
\end{equation}
which is a physical delay of $\tau$ frames only if
\begin{equation}
    d_{s,\tau}^{(ab,q)}=\tau.
    \label{eq:supp-valid-frame-lag}
\end{equation}
Define the gap indicator
\begin{equation}
    G_{s,\tau}^{(ab,q)}
       =\mathbb{1}\!\left\{
          d_{s,\tau}^{(ab,q)}\ne \tau
        \right\}.
    \label{eq:supp-gap-indicator}
\end{equation}
Thus $G_{s,\tau}^{(ab,q)}=1$ marks a row crossing an extraction gap. For
selected frames $\{10,11,25,26\}$, one compressed step spans either one or
fourteen acquisition intervals. Equivalently, partition the selected frames
into maximal contiguous runs
\begin{equation}
   \mathcal{I}_{ab}^{(q)}
      = \bigcup_{r=1}^{R_{ab}}\{u_r,u_r+1,\ldots,v_r\},
      \qquad u_{r+1}>v_r+1.
   \label{eq:supp-contiguous-runs}
\end{equation}
where dependence of $R_{ab}$ on $q$ is suppressed. Compression joins $v_r$ to
$u_{r+1}$, creating
\begin{equation}
    \Delta^{\mathrm{stitch}}_{\ell,r}
       =\widetilde{Y}_{\ell,u_{r+1}}-\widetilde{Y}_{\ell,v_r},
       \qquad u_{r+1}-v_r>1.
    \label{eq:supp-stitched-increment}
\end{equation}
\begin{samepage}
This increment summarizes unobserved decay, activity, artefact correction, and
smoothing within the omitted interval, not a one-frame observation. Before conditioning,
the compressed covariance at lag $\tau$ separates into physical-lag and gap
terms:
\begin{align}
 \widehat{\gamma}^{\mathrm{cmp}}_{ab}(\tau)
    &=
      \frac{1}{M_{ab}-p}
      \sum_{s=p}^{M_{ab}-1}
      (x_s-\bar{x})(y_s-\bar{y}) \nonumber\\
    &=
      \widehat{\gamma}^{\mathrm{contig}}_{ab}(\tau)
      +\widehat{\gamma}^{\mathrm{gap}}_{ab}(\tau),
      \label{eq:supp-compressed-covariance}\\
 \widehat{\gamma}^{\mathrm{gap}}_{ab}(\tau)
    &=
      \frac{1}{M_{ab}-p}
      \sum_{\{s:G_{s,\tau}^{(ab,q)}=1\}}
      (x_s-\bar{x})(y_s-\bar{y}).
    \label{eq:supp-gap-covariance}
\end{align}
\end{samepage}
Here $\bar{x}$ and $\bar{y}$ are complete compressed-sample means and
$\widehat{\gamma}^{\mathrm{contig}}_{ab}(\tau)$ restricts the normalized sum to
$G_{s,\tau}^{(ab,q)}=0$. Conditioning replaces $x_s$ and $y_s$ with residuals
without changing gap alignment. Circular shifts therefore define a pseudotime
null, not a uniform physical-time null. Unless
Equation~\eqref{eq:supp-valid-frame-lag} holds, significance concerns the
selected-event process. Physical mode enforces original-frame lags and optional
segment boundaries; legacy compressed mode neither delay-weights samples nor
guarantees equal effective samples across edges.

An edge at compressed lag one means that one selected event precedes another in
the pair-specific sequence. It does not mean that the observations are one
imaging frame apart. Reporting the event mode and the distribution of physical
gaps is therefore necessary to give the lag a reproducible meaning.

\subsection{Inference and simulation settings}
\label{sec:supp-reproduction-settings}

Table~\ref{tab:supp-inference-settings} summarizes the inference settings
for each analysis.

\begin{table}[tbp]
\centering
\caption{fastC-GC/fastC-GC* inference settings. $B$ is the surrogate count;
$p$ is conditioning depth; lag is the tested maximum. BH families contain
eligible ordered nonself pairs within method, representation, case, and
recording or simulation unit. ``Unspecified'' and $--$ denote settings that
could not be established; these analyses retain the calibration limitations
described in the text.}
\label{tab:supp-inference-settings}
\manuscripttablefont
\setlength{\tabcolsep}{3pt}
\begin{tabularx}{\linewidth}{@{}>{\raggedright\arraybackslash}p{0.22\linewidth}rrr>{\raggedright\arraybackslash}p{0.16\linewidth}>{\raggedright\arraybackslash}X@{}}
\toprule
Analysis & $B$ & $p$ & Lag & Probability & Decision rule \\
\midrule
Static & 1000 & 2 & 1 & Unspecified & No BH; marginal $\alpha=.01$, conditional $\beta=.001$ \\
Matched dynamic & 1000 & 1--3 & 1 & Add-one & BH, $\alpha=.05$; depth one primary \\
Confounding & 1000 & 1--3 & 1 & Add-one & BH, $\alpha=.05$; depth one primary \\
Episodic selected & 1000 & 1 & 1 & Unspecified & Nominal BH, $\alpha=.05$ \\
Legacy empirical & 1000 & 1 & 1 & $k/B$ & Nominal BH and unadjusted comparator, $\alpha=.05$ \\
Matched empirical & 6000 & 1--3 & 1 & Add-one & BH, $\alpha=.05$; depth one primary \\
Empirical OASIS & 1000 & $--$ & 3 & Unspecified & BH, $\alpha=.05$; lag selection outside family \\
Threshold calibration & 1000 & 1 & 1 & Unspecified & Nominal BH, $\alpha=.05$ \\
Signed/cross-phase & 1000 & 1 & 1 & Add-one & BH, $\alpha=.05$ \\
\bottomrule
\end{tabularx}
\end{table}

The matched dynamic generator used four episodes, 24-frame rise phases,
an eight-frame rise waveform, one-frame propagation, rise persistence 0.9,
independent noise SD 0.05, spontaneous-event probability 0.025, and
transmission probability 0.8. In zero-based node notation its two rise graphs
were $\{0\to1,1\to2,2\to3\}$ and $\{0\to4,2\to1,3\to2\}$,
alternating across episodes. The fall graphs were $\{0\to1,2\to4\}$ and
$\{0\to2,2\to3\}$. Scenario A used independent falls. B added causal fall
propagation with transmission one and drop fraction 0.35; C used the same
graphs with fall persistences $(.72,.80,.86,.92,.95)$ and changed overlap.
The evaluated union target was fixed across replicates; the study did not estimate
the times at which individual edges switched.

The confounding generator used the chain $0\to1\to2\to3\to4$ with
persistence 0.88, independent noise SD 0.04, spontaneous-event probability
0.02, and transmission probability 0.85. Shared observation noise had SD
0.12. The hidden-driver setting simulated a sixth node with edges $5\to1$
and $5\to3$, then omitted it from observed matrices. These binary
event-generating graphs have transmission probabilities rather than VAR
connection-strength coefficients.

No IAAFT or bout-preserving surrogate experiment was performed.

\section{Additional Results}
\label{sec:supp-results}
\suppressfloats[t] 

\subsection{Recording-specific empirical connectivity}
\label{sec:supp-empirical-connectivity}

\noindent
\begin{minipage}[t]{0.49\linewidth}
    \vspace{0pt}
    \centering
    \includegraphics[width=\linewidth]{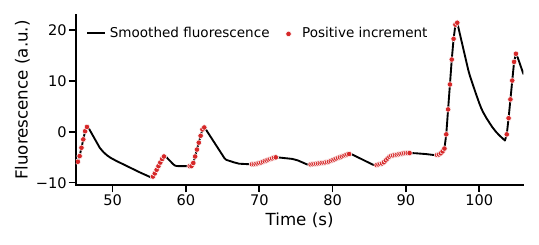}
    \captionsetup{font=small,skip=3pt}
    \captionof{figure}{Rising-flank selection in Case-D F5T2 (45--106 s).}
    \label{fig:supp-rise-extraction}
\end{minipage}\hfill
\begin{minipage}[t]{0.48\linewidth}
    \vspace{0pt}
    \small
    F3T2 and F5T2 complement the main-text F3T1 comparison. This Case-D F5T2
    trace illustrates selection at 4 Hz. Red markers identify frames with
    positive first difference ($\delta=0$), without a sustained-run filter.
    They indicate
    selected fluorescence amplitudes, not spikes. The Case-C connectivity
    plates were fitted separately.
\end{minipage}
\par\medskip

\begin{figure}[t]
\centering
\includegraphics[width=\linewidth]{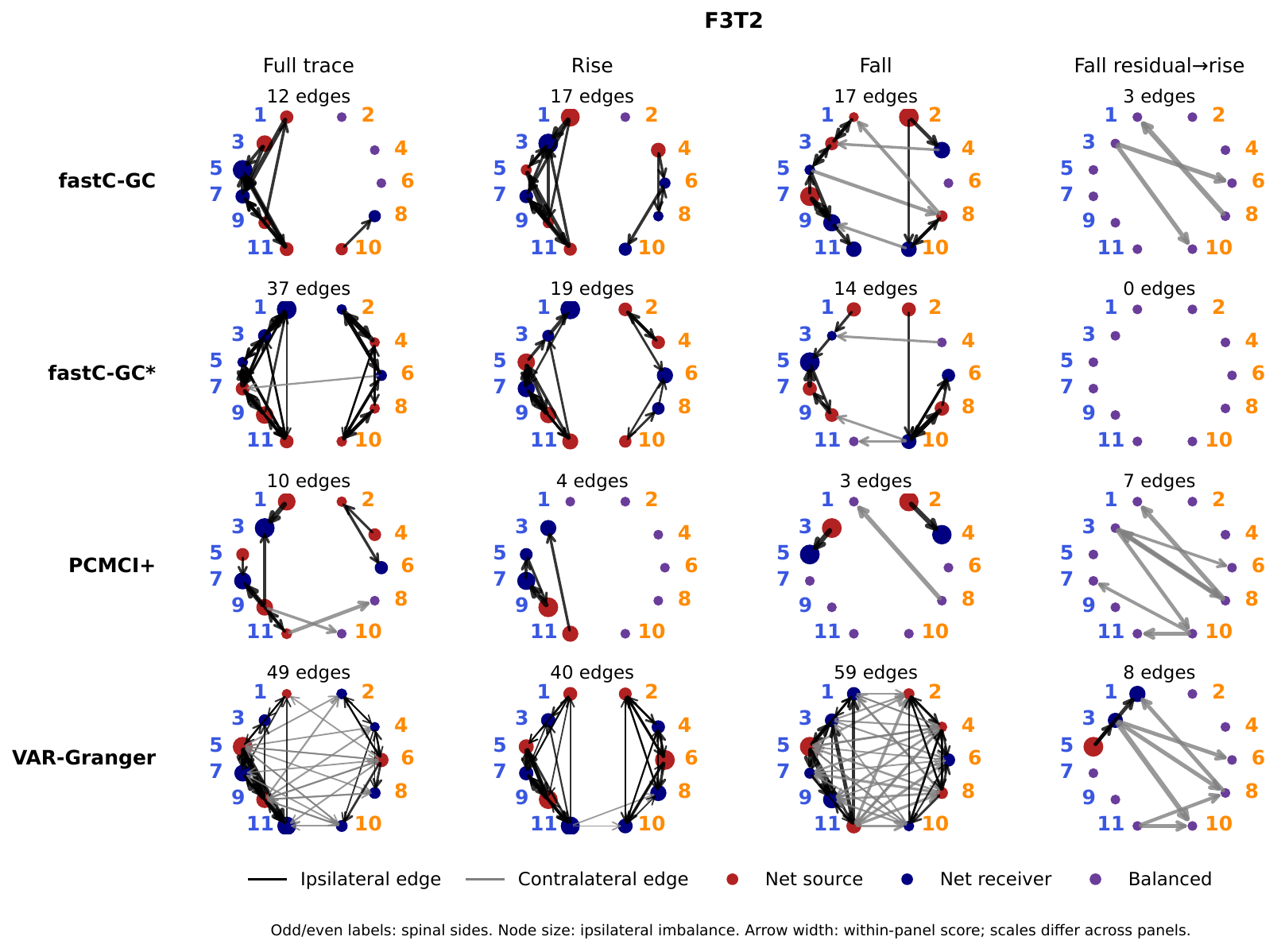}
\caption{Case-C F3T2 connectivity.
Rows compare fastC-GC, fastC-GC*, PCMCI+, and VAR-Granger; columns show full
trace, rise increments, fall increments, and source-fall-residual-to-target-rise.
There are 11 ROIs and 110 possible ordered nonself links.
Arrow widths are normalized within panels.}
\label{fig:supp-empirical-connectivity-f3t2}
\label{fig:supp-empirical-connectivity-f3t2-fall}
\end{figure}

\begin{figure}[!t]
\centering
\includegraphics[width=\linewidth]{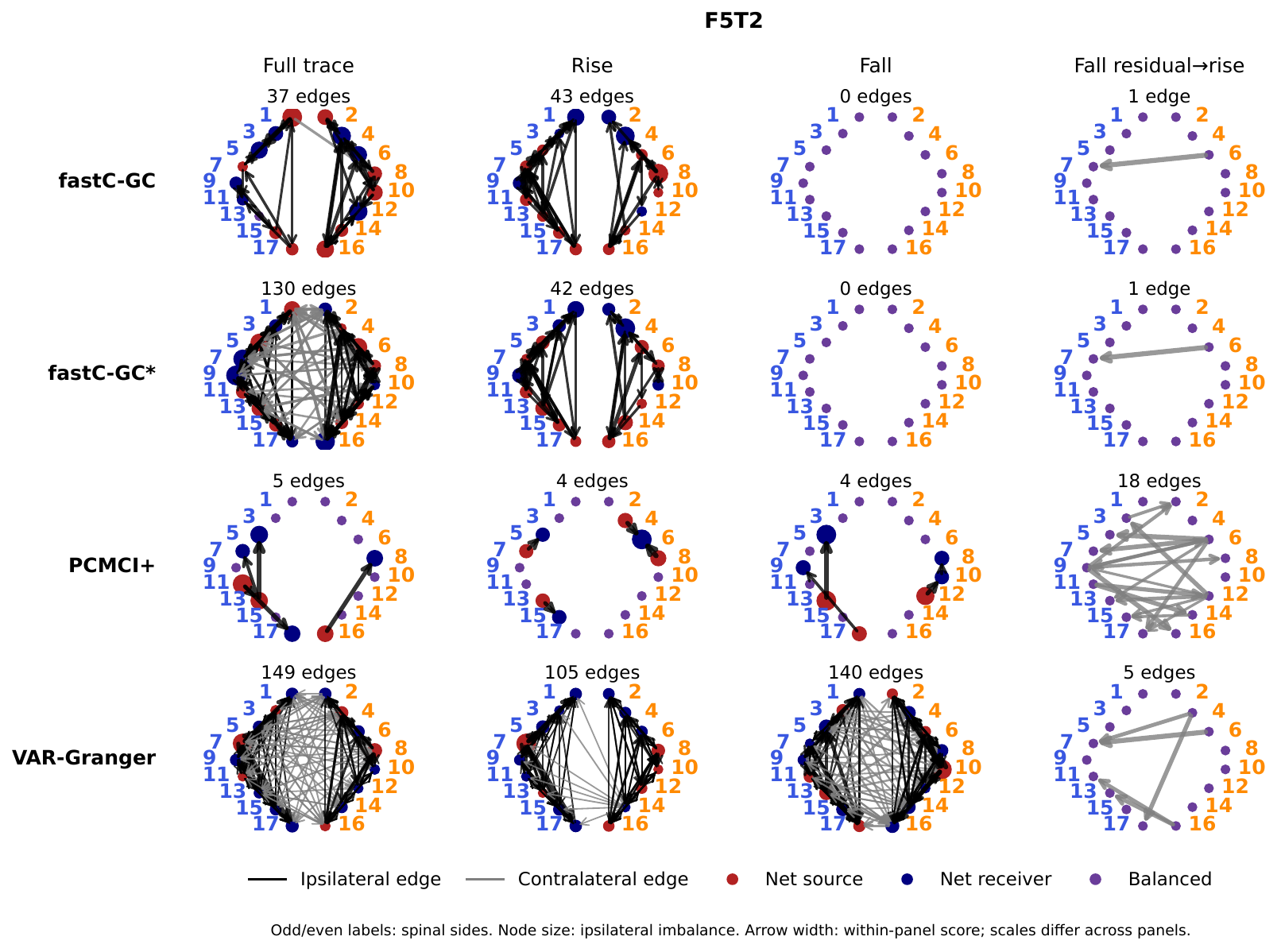}
\caption{Case-C F5T2 connectivity.
Rows compare fastC-GC, fastC-GC*, PCMCI+, and VAR-Granger; columns show full
trace, rise increments, fall increments, and source-fall-residual-to-target-rise.
There are 17 ROIs and 272 possible ordered nonself links; both fastC-GC fall graphs are empty.
Arrow widths are normalized within panels.}
\label{fig:supp-empirical-connectivity-f5t2}
\label{fig:supp-empirical-connectivity-f5t2-fall}
\end{figure}

Figures~\ref{fig:supp-empirical-connectivity-f3t2} and
\ref{fig:supp-empirical-connectivity-f5t2} compare the inferred connectivity
across representations in F3T2 and F5T2. The cross-phase analysis tests source
fall residuals against target rises.

F3T2 illustrates how equal density can conceal a topology change. fastC-GC
retains 17 rise and 17 fall edges, sharing only five. All rise edges are
ipsilateral; four fall edges are contralateral. PCMCI+ retains four rise and
three fall edges, whereas VAR-Granger retains 40 and 59.

In F5T2, fastC-GC and fastC-GC* retain 43 and 42 all-ipsilateral rise edges and share
36. Their empty fall graphs differ from PCMCI+ (four fall edges) and
VAR-Granger (140). Full-trace counts also differ, with 37 fastC-GC and 130 fastC-GC*
edges. Every nonempty fall-residual-to-rise panel contains only contralateral
links. Anatomical concentration alone cannot rank these graphs by accuracy.

\subsection{Conditioning-depth sensitivity}
\label{sec:supp-conditioning-depth}

\begin{figure}[!t]
    \centering
    \includegraphics[width=\linewidth]{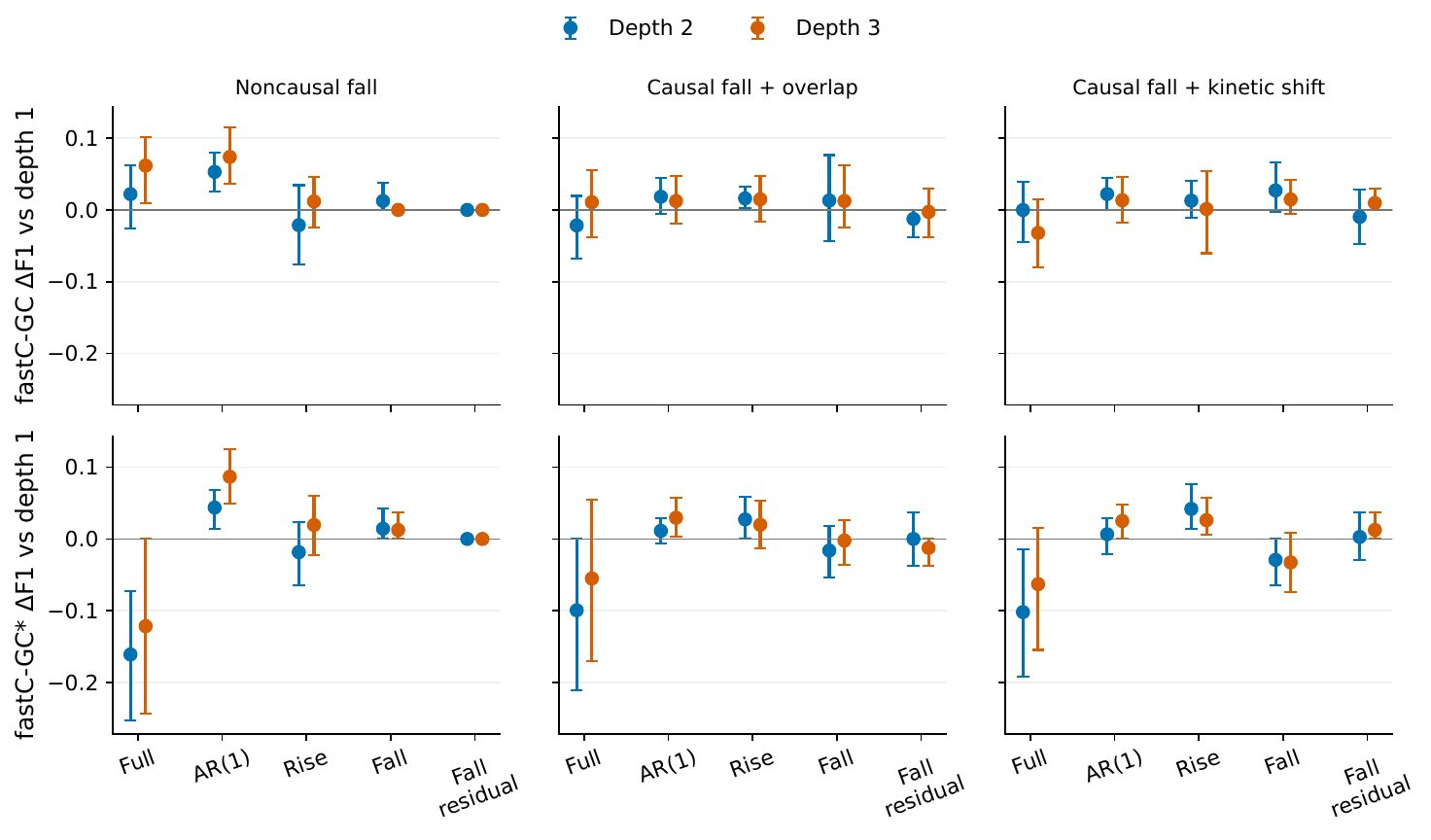}
    \caption{Paired change in union-truth F1 from conditioning depth
    one to depths two and three (20 replicates; 95\% bootstrap intervals).}
    \label{fig:supp-conditioning-depth}
\end{figure}

Figure~\ref{fig:supp-conditioning-depth} asks whether the fastC-GC/fastC-GC* result is
sensitive to the number of conditioning pasts while retaining the primary
replicates and lag-one truth. Depth one is the declared analysis; depths two and
three are sensitivity settings. PCMCI+ and VAR-Granger lack the same
conditioning-depth parameterization, so changing their lag order would answer a
different question.

    None of the 60 union-truth F1 contrasts survived Holm correction. Fourteen
    FPR contrasts did, all reductions of 0.088--0.243, and all occurred for the
    full-trace or AR(1)-innovation inputs rather than rise, fall, or fall
    residuals. Deeper conditioning therefore removed some candidate relations
    in the information-richer inputs without a robust improvement in recovery.
    This result supports retaining depth one as the primary comparison, not
    selecting a preferred depth retrospectively from the evaluation curves.

\subsection{Static event-recovery details}

Across ten networks, rise recall exceeded fall in 9/10
algorithm--condition combinations; fastC-GC* reversed under shared input, and
$W_{\mathrm{IC}}$ did not track recovery consistently. Across conditions,
rise-minus-fall recall ranged from 0.198 to 0.734 for fastC-GC and $-0.112$ to 0.524
for fastC-GC*, whereas $\Delta W_{\mathrm{IC}}$ ranged from $-0.018$ to 0.054 and
$-0.053$ to 0.046, respectively. In the separate event-detection task, with graph-independent
MAD$\times3$ calibration and two-frame matching, AR(1) innovation and OASIS had
event precision/recall/F1 of 0.152/0.892/0.253 and 0.151/0.979/0.253.
Means of the trace-level median absolute timing errors were 0.008 and
0 frames. OASIS improved event recall and timing, with the same rounded F1.

The weak correspondence between $W_{\mathrm{IC}}$ and known-edge recovery is
important for the biological analysis. A graph can concentrate its few
retained edges ipsilaterally and obtain a high anatomical ratio while still
missing many true edges or including false ones. We therefore report
anatomical concentration with density and edge count rather than treating it as
an accuracy surrogate.

\subsection{fastC-GC threshold sensitivity and onset-detector calibration}

Each of eight onset-detection realizations contained six single-onset and two
null ROIs. Figure~\ref{fig:calibration-and-onset}
shows F1; thresholding retained recall 1.000, but precision fell to 0.911 and
0.844 under first-difference and AR(1) calibration, with mean median timing
errors of 0.063 and 4.250 frames. Change-point and template errors were
0.375/0.500 and 0.500/0.688 frames. The test excludes overlapping and
saturated transients.

\subsection{fastC-GC/fastC-GC* event-selection and fall-propagation extensions}

Table~\ref{tab:dynamic-a} contains pair-specific fastC-GC/fastC-GC* event-selection
results; Figure~\ref{fig:matched-dynamic-recovery} shows the distinct matched
four-method full-axis estimand.

For each ordered pair and sampler, we recorded the exact count $n$ and the
descriptive AR(1)-adjusted proxy
\begin{equation}
    n_{\mathrm{eff}}=
    n\frac{1-\widehat{\rho}_{x}(1)\widehat{\rho}_{y}(1)}
           {1+\widehat{\rho}_{x}(1)\widehat{\rho}_{y}(1)},
    \label{eq:supp-effective-sample-proxy}
\end{equation}
clipped to $[1,n]$; it is not an independent-sample count. Only 6.1\% of
zero-threshold frames lay within declared rise episodes. Median edge--nonedge
count differences were 3.65 in compressed and 4.33 in physical time. Under
overlap, mean F1 for rise, AR(1) innovation, fall, and fall residual was
$0.138/0.527/0/0$ for fastC-GC and $0.071/0.506/0/0$ for fastC-GC*. Under shifted
kinetics, the corresponding values were $0.138/0.481/0/0$ and
$0.071/0.429/0.063/0$. Wider lags
remained weak (rise F1 0.036--0.167; fall 0--0.125; fall residual 0--0.063).

\subsection{Feasibility of a temporal prior}
\label{sec:supp-temporal-prior-results}

\begin{figure}[!t]
    \centering
    \includegraphics[width=0.78\textwidth]{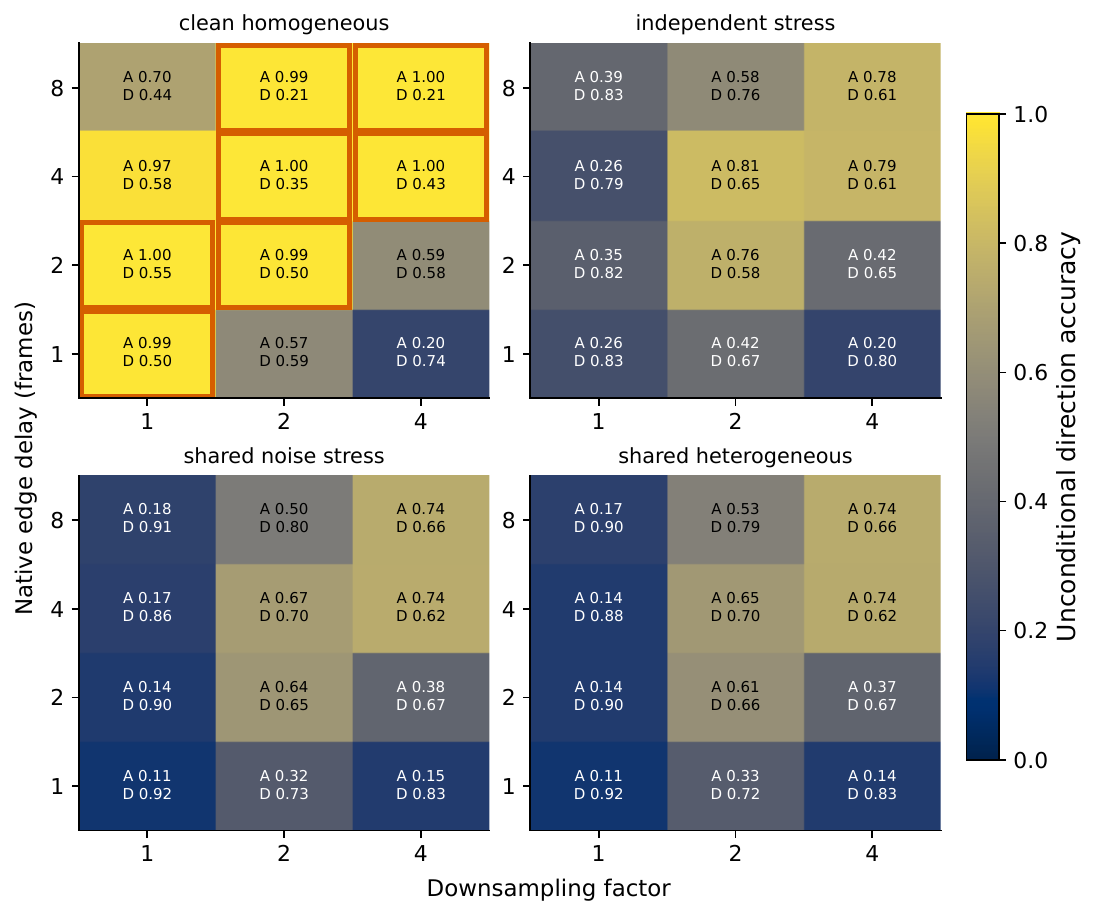}
    \caption{Temporal-resolvability map across 20 replicates. A is mean unconditional
    direction accuracy and D is candidate density. Orange outlines mark cells
    meeting coverage and accuracy $\geq0.90$, density $\leq0.60$, joint
    passage in at least 80\% of replicates, and an adjacent passing cell. No causal
    graph is fitted in this screen.}
    \label{fig:supp-temporal-resolvability-map}
\end{figure}

Figure~\ref{fig:supp-temporal-resolvability-map} asks when the three-state
temporal screen preserves enough ordering information to restrict a later
causal analysis. Color gives mean unconditional direction accuracy, the cell
annotations give accuracy (A) and candidate density (D), and the orange outline
requires the complete declared coverage, accuracy, density, and
replicate-replication gate. No causal learner is fitted in this screen.

    Only 7 of 48 primary fluorescence cells passed, all in the clean,
    homogeneous regime. Their true-edge coverage was 1.000, unconditional
    direction accuracy 0.994--1.000, and candidate density 0.205--0.546; no
    setting with stronger independent noise, shared noise, or heterogeneous
    decay passed the complete gate. Passing also cannot be reduced to a single
    delay-to-frame rule: native delay four without downsampling met the mean
    thresholds, yet only 6 of 20 replicates passed jointly. The map therefore
    supports a regime-specific measurement screen rather than a universal
    temporal-order constraint.

    Averaged over the clean acquisition grid, direction accuracy was 1.000 for
    native events, 0.551 after point sampling, 0.876 for sampled noiseless
    calcium, and 0.835 after observation noise. These diagnostic layers
    distinguish losses due to acquisition and observation, but do not show
    improved causal graph recovery.

\subsection{Four-method empirical OASIS summaries}

Table~\ref{tab:supp-empirical-oasis} complements the rise--fall comparison with
a common kinetics-aware preprocessing step. Each summary covers six graphs:
three recordings from two fish, each analyzed using raw and smoothed
fluorescence. Every method receives the same OASIS event or denoised matrix at
maximum lag three. Anatomical scores use binary retained lagged edges and omit
contemporaneous PCMCI+ marks.

\begin{table}[!t]
    \centering
    \caption{Four-method empirical OASIS graph summaries at maximum
    lag three; values are mean (SD) across six graphs per method and output.}
    \label{tab:supp-empirical-oasis}
    \manuscripttablefont
    \setlength{\tabcolsep}{4pt}
    \begin{tabular}{llccc}
        \toprule
        Method & OASIS output & Edge density & $W_{\mathrm{IC}}$ & $W_{\mathrm{RC}}$ \\
        \midrule
        \multirow{2}{*}{fastC-GC} & Events   & 0.166 (0.046) & 0.986 (0.022) & 0.551 (0.109) \\
         & Denoised & 0.172 (0.073) & 1.000 (0.000) & 0.570 (0.077) \\
        \midrule
        \multirow{2}{*}{fastC-GC*} & Events   & 0.161 (0.098) & 0.988 (0.026)$^\dagger$ & 0.505 (0.070)$^\dagger$ \\
         & Denoised & 0.250 (0.095) & 1.000 (0.000) & 0.523 (0.027) \\
        \midrule
        \multirow{2}{*}{PCMCI+} & Events   & 0.057 (0.020) & 0.977 (0.037) & 0.506 (0.159) \\
         & Denoised & 0.048 (0.015) & 0.958 (0.065) & 0.708 (0.267) \\
        \midrule
        \multirow{2}{*}{VAR-Granger} & Events   & 0.276 (0.036) & 0.966 (0.052) & 0.544 (0.087) \\
         & Denoised & 0.270 (0.045) & 0.969 (0.038) & 0.551 (0.082) \\
        \bottomrule
    \end{tabular}
    \par\smallskip
    \raggedright\manuscripttablefont $^\dagger$Five nonempty graphs are summarized because
    one fastC-GC* event graph was empty. With no empirical event or edge truth, the
    entries describe graph structure rather than accuracy.
\end{table}

Common OASIS preprocessing preserves pronounced differences between learners.
PCMCI+ remains the sparsest and VAR-Granger the densest for both outputs,
whereas fastC-GC* changes more strongly between event estimates and denoised
traces. At the same time, $W_{\mathrm{IC}}$ remains between 0.958 and 1.000
across all method--output combinations despite the much wider density range of
0.048--0.276. Anatomical concentration therefore does not resolve which
retained edges are correct; the table remains a preprocessing sensitivity
analysis.

\subsection{fastC-GC/fastC-GC* finite permutation sensitivity}

This sensitivity applies only to fastC-GC/fastC-GC*; PCMCI+ and VAR-Granger used
analytical tests and have no surrogate-count axis. In the three-replicate F3T1
unsmoothed-fluorescence comparisons at 500, 1000, 2500, and 5000 shifts, adjusted-probability
variability decreased but graph metrics were not monotone; empty fall graphs
gave a tautological Jaccard of one. Stabilization in other recordings remains
unestablished.

More shifts improve the resolution of a Monte Carlo probability but do not
guarantee a stable graph when several edge statistics lie near the decision
boundary. A complete convergence analysis would repeat the surrogate procedure
across replicates and recordings, examine edgewise probabilities, and include any
best-lag search in the multiplicity family.

\subsection{Processed-trace eligibility audit}

Table~\ref{tab:supp-empirical-eligibility} covers all nine recordings. Drift is
the absolute fitted change divided by ROI interquartile range; split-$\mu$ is
the absolute half-to-half mean change on the same scale, and split-$\sigma^2$
the absolute base-two log variance ratio. ROI counts are shown before and after
archived exclusions; $\rho_1$, event density, and SNR are medians across
retained ROIs, and Art. marks an archived artefact-frame annotation. No
retrospective threshold was used.

\begin{table}[!t]
    \centering
    \caption{Processed-trace eligibility audit for nine recordings.}
    \label{tab:supp-empirical-eligibility}
    \manuscripttablefont
    \setlength{\tabcolsep}{3pt}
    \begin{tabular}{lrrrrrrrrr}
        \toprule
        Recording & Frames & ROIs & Drift & Split-$\mu$ & Split-$\sigma^2$ &
        $\rho_1$ & Event density & SNR & Art. \\
        \midrule
        F1T1 & 984  & 22/20 & .003 & .049 & .149 & .971 & .280 & 3.77 & No \\
        F1T2 & 1000 & 14/12 & .003 & .030 & .199 & .978 & .266 & 3.51 & No \\
        F3T1 & 1000 & 14/14 & .007 & .057 & .326 & .968 & .256 & 4.08 & Yes \\
        F3T2 & 1000 & 11/11 & .007 & .036 & .349 & .976 & .219 & 4.54 & Yes \\
        F4T1 & 1000 & 9/9   & .003 & .057 & .356 & .986 & .145 & 10.99 & No \\
        F5T1 & 1000 & 15/13 & .002 & .016 & .254 & .968 & .219 & 4.50 & No \\
        F5T2 & 1000 & 19/17 & .005 & .076 & .068 & .963 & .217 & 4.95 & Yes \\
        F6T1 & 1000 & 20/12 & .014 & .039 & .557 & .959 & .311 & 5.17 & Yes \\
        F6T2 & 1000 & 17/11 & .004 & .053 & .093 & .949 & .311 & 5.15 & No \\
        \bottomrule
    \end{tabular}
\end{table}

The retained matrices remain strongly serially dependent: median lag-one
autocorrelation ranges from 0.949 to 0.986. Event density varies from 0.145 to
0.311, and retained ROI counts from 9 to 20, so the available temporal and
population support differs substantially among recordings. These ranges
motivate recording-specific reporting, but do not define a retrospective
eligibility threshold.

All traces were finite, nonconstant, and lacked repeated extreme-value runs.
Raw movie motion, neuropil contamination, and saturation could not be audited;
the archive does not explain the legacy F3T1/F3T2/F5T2 selection.

These checks rule out several obvious failures of the processed matrices, but
they cannot certify the underlying image extraction. A smooth finite trace can
still contain shared motion, neuropil signal, or saturation. The audit supports
transparent eligibility reporting; it does not establish that all nine
recordings satisfy the biological assumptions of CIH.

\subsection{Proposed calibration protocol and stop rule}
\label{sec:supp-proposed-protocol}

The sensitivity experiment illustrates a prospective calibration workflow. In
applications that estimate a threshold from the data, calibration should
precede graph fitting. First differences or fitted AR(1) residuals supply a
robust center $m_i$ and scale
$s_i=1.4826\,\operatorname{median}|r_{i,t}-m_i|$, giving
$\delta_i=\max\{m_i+\kappa s_i,0\}$ for $\kappa\in\{2,3,4\}$. Every candidate
setting is retained; no threshold is chosen from its recovered graph. The
held-out synthetic calibration experiments followed the applicable steps in
this workflow. The primary empirical and episodic analyses instead retained
the inherited choice $\delta_i=0$, and the static benchmark fixed
$\delta_i=0.05$; they should not be read as empirically calibrated
applications of the full protocol. Table~\ref{tab:calibration-protocol}
summarizes the recommended prospective workflow.

\begin{center}
\begin{minipage}{0.80\linewidth}
    \centering
    \captionof{table}{Recommended prospective calibration and reporting protocol. The
    sequence separates measurement eligibility from graph fitting; a failed
    gate returns no inference for the affected analysis.}
    \label{tab:calibration-protocol}
    \manuscripttablefont
    \setlength{\tabcolsep}{3pt}
    \begin{tabularx}{\linewidth}{@{}p{0.05\linewidth}p{0.17\linewidth}X@{}}
        \toprule
        Step & Quantity & Proposed rule \\
        \midrule
        1 & Provenance and quality & Record indicator, frame rate, extraction,
        missing frames, drift, saturation, motion, mixing, and episode boundaries. \\
        2 & Calibration split & Separate calibration replicates or empirical episodes
        before fitting a biological graph. \\
        3 & Smoothing & Compare only a small declared family using onset
        distortion, residual noise, and retained events. \\
        4 & Rise threshold & Estimate ROI-specific MAD rules from calibration
        frames and retain the full multiplier grid. \\
        5 & Lag order & Convert the physical delay interval to frames and reject
        delays that the acquisition rate cannot resolve. \\
        6 & Event time & Keep the physical frame axis as primary; label compressed
        pseudotime as a sensitivity analysis and block cross-segment lag pairs. \\
        7 & Sample support & Require enough reliable runs and contiguous lag pairs
        for every tested source and target. \\
        8 & Null and multiplicity & Declare the surrogate, eligible ordered-pair
        family, and false-discovery-rate rule before fitting. \\
        \bottomrule
    \end{tabularx}
\end{minipage}
\end{center}

Under this prospective protocol, failure at the signal-quality,
temporal-resolution, or effective-sample gate returns ``insufficient data,''
``insufficient temporal resolution,'' or ``insufficient effective samples,''
as appropriate.
Passing all three gates establishes only that the analysis is interpretable
under the declared model. It does not provide evidence for an edge.

\subsection{Assumptions governing interpretation}

Table~\ref{tab:supp-assumptions} separates requirements for a useful onset
representation from the stronger assumptions needed for causal
interpretation. The entries pair each requirement with the failure it guards
against and the check or response needed when that requirement is uncertain;
they are not a list of conditions already verified in the empirical archive.

Completed checks include processed-trace and episodic-sample audits, add-one and
single-recording permutation/threshold sensitivities, an LPCMCI comparison, and
an empty-truth fall-residual-to-rise falsification. Raw movie quality and
recording-wide permutation convergence remain unavailable.

\begin{center}
\begin{minipage}{0.98\linewidth}
    \centering
    \captionof{table}{Assumptions and falsification checks for interpreting rising
    flanks as onset signals.}
    \label{tab:supp-assumptions}
    \manuscripttablefont
    \setlength{\tabcolsep}{4pt}
    \begin{tabularx}{\linewidth}{@{}>{\raggedright\arraybackslash}p{0.24\linewidth}>{\raggedright\arraybackslash}X>{\raggedright\arraybackslash}p{0.38\linewidth}@{}}
        \toprule
        Assumption or criterion & Why it matters & Required check or response \\
        \midrule
        Eligible transient morphology &
        CIH requires onset increments separable from slower tails &
        Declare morphology and kinetic checks; reject overlapping, saturated,
        plateau, oscillatory, or biphasic responses unless modeled \\
        Observation representation preserves informative timing &
        Kinetics can obscure event order &
        Compare full trace, AR(1) innovation or OASIS, rise, and fall on matched
        full-axis inputs \\
        Fall residual as a working null &
        Reduced firing, state, or kinetic error can make falls informative &
        Test source fall residuals against later target rises under declared
        cross-phase truth or a calibrated null \\
        Adequate temporal resolution &
        Sub-frame delays may be unidentifiable &
        Use a resolvability map; make no temporal-order inference after a failed gate \\
        Approximate stationarity &
        Network or behavioral changes can invalidate pooling &
        Segment by declared state and check stability \\
        Controlled artefacts &
        Shared noise can generate false directed links &
        Use quality control, preprocessing sensitivity, and temporal nulls \\
        Adequate event signal and sample count &
        Strict thresholds remove events; permissive thresholds admit noise &
        Calibrate without graph inspection; report samples and estimable lag pairs \\
        Causal sufficiency for CSL interpretation &
        Omitted neural or behavioral inputs can mimic links &
        State assumptions, avoid synaptic or interventional claims, compare
        confounders, and retain PAG ambiguity where available \\
        Probabilities calibrated for a finite number of surrogates &
        Zero Monte Carlo probabilities invalidate exact FDR claims &
        Apply the add-one correction, check shift convergence, and include
        multi-lag selection in the family \\
        \bottomrule
    \end{tabularx}
\end{minipage}
\end{center}

\end{appendices}

\bibliography{references}

\end{document}